\documentclass[sigconf,screen,nonacm]{acmart}

\usepackage{graphicx}      %

\usepackage{amsmath,amssymb,amsfonts}
\usepackage{array}
\usepackage{etoolbox}
\usepackage{float}
\usepackage{textcomp}
\hypersetup{hidelinks}
\graphicspath{{figures/}}  %
\usepackage{booktabs}
\usepackage{tabularx}
\usepackage{makecell}      %

\usepackage{stfloats}      %
\usepackage{placeins}      %
\usepackage{pifont}        %
\usepackage{fontawesome5}  %
\usepackage{tikz}          %
\usetikzlibrary{arrows.meta, positioning, calc, decorations.pathreplacing, shapes.geometric, backgrounds}
\usepackage{xcolor}        %
\usepackage{fontawesome5}   %
\definecolor{linkmagenta}{HTML}{C2185B}
\usepackage{colortbl}      %
\definecolor{hmBlue}{HTML}{7E9CD8}
\newcommand{\hmc}[1]{\cellcolor{hmBlue!#1}}
\definecolor{mabBlue}{HTML}{2F6FE0}    %
\definecolor{mabGreen}{HTML}{2E9E5B}   %
\definecolor{mabOrange}{HTML}{EC9011}  %
\definecolor{mabPurple}{HTML}{6A57D0}  %

\definecolor{mabRed}{HTML}{D33A2C}                      %
\DeclareRobustCommand{\hbfull}{\tikz[baseline=-0.65ex]\fill[black!80] (0,0) circle (0.75ex);}
\DeclareRobustCommand{\hbhalf}{\tikz[baseline=-0.65ex]{\draw[black!80,line width=0.45pt] (0,0) circle (0.75ex);\fill[black!80] (0,0.75ex) arc (90:270:0.75ex) -- cycle;}}
\DeclareRobustCommand{\hbnone}{\tikz[baseline=-0.65ex]\draw[black!80,line width=0.45pt] (0,0) circle (0.75ex);}
\newcommand{\taskBP}{64\,KB Branch Predictor}
\newcommand{\taskBPBTBLLC}{Joint BP/BTB/LLC Design}
\newcommand{\taskDRAM}{DRAM Scheduler}
\newcommand{\taskSim}{Simulator Prototyping}
\newcommand{\taskAccelDSE}{Accelerator DSE}
\newcommand{\taskDOSA}{DOSA Reproduction}
\newcommand{\taskLLMMap}{LLM Accelerator Mapping}
\newcommand{\taskSparseAttn}{Sparse-Attention RTL}
\newcommand{\taskCGRA}{CGRA Compiler}
\newcommand{\taskCUDA}{CUDA Model Suite}
\newcommand{\taskISA}{MX ISA Extension}
\newcommand{\taskQuantum}{Neutral-Atom Compiler}
\newcommand{\taskFPGA}{Multi-FPGA Partitioning}
\newcommand{\taskSpMV}{M2NDP SpMV Kernel}
\newcommand{\taskPIM}{NN-PIM Co-design}
\newcommand{\ablationtag}[1][]{\textbf{\textit{Ablation\ifx\relax#1\relax\else: #1\fi.}}} %
\newcounter{takeaway}
\newenvironment{takeawaybox}{\par\smallskip\noindent\refstepcounter{takeaway}\textbf{Takeaway~\thetakeaway:}~}{\par\smallskip} %
\newif\ifparaids \paraidsfalse %
\def\paradraftword{draft}\def\paralockedword{locked}
\DeclareRobustCommand{\unrev}[1]{\ifparaids{\leavevmode{\color{gray!70!black}#1}}\else#1\fi} %
\newenvironment{para}[2]{%
  \par\def\parastatus{#2}%
  \ifparaids
    \ifx\parastatus\paradraftword\color{gray!70!black}\fi
    \noindent{\tiny\sffamily\textcolor{blue!60!black}{[#1\ifx\parastatus\paradraftword\ draft\fi\ifx\parastatus\paralockedword\ locked\fi]}}\ %
  \fi
}{\par}
\usepackage{soul}                        %
\usepackage{fvextra}                      %
\definecolor{tbdblue}{HTML}{CFE6FF}

\usepackage[most]{tcolorbox}
\newtcolorbox{tbdbox}{breakable, colback=tbdblue, boxrule=0pt, sharp corners,
  left=4pt, right=4pt, top=3pt, bottom=3pt, boxsep=0pt, before skip=4pt, after skip=4pt}
\definecolor{revyellow}{HTML}{FFE9A0}
\definecolor{vjred}{HTML}{B00020}

\newif\ifshowcitationhighlights
\showcitationhighlightsfalse
\newcommand{\markyellowbib}[1]{\csgdef{yellowbib@#1}{}}
\newcommand{\markyellowcites}[1]{\forcsvlist{\markyellowbib}{#1}}
\newif\ifyellowbibopen
\newcommand{\closeyellowbib}{%
  \ifyellowbibopen\end{tcolorbox}\global\yellowbibopenfalse\fi}
\AtBeginEnvironment{thebibliography}{%
  \let\originalbibitem\bibitem
  \renewcommand{\bibitem}[2][]{%
    \closeyellowbib
    \ifstrempty{#1}{\originalbibitem{#2}}{\originalbibitem[#1]{#2}}%
    \ifshowcitationhighlights\ifcsdef{yellowbib@#2}{%
      \global\yellowbibopentrue
      \begin{tcolorbox}[breakable,colback=revyellow,boxrule=0pt,
        sharp corners,boxsep=0pt,left=2pt,right=2pt,top=1pt,bottom=1pt,
        before skip=0pt,after skip=0pt]}{}\fi}}
\AtEndEnvironment{thebibliography}{\closeyellowbib}
\DeclareRobustCommand{\ycite}[1]{%
  \markyellowcites{#1}%
  \ifshowcitationhighlights
    \begingroup\setlength{\fboxsep}{1pt}\colorbox{revyellow}{\color{black}\strut\cite{#1}}\endgroup
  \else\cite{#1}\fi}

\newtcolorbox{revbox}{breakable, colback=revyellow, coltext=black, boxrule=0pt, sharp corners,
  left=4pt, right=4pt, top=3pt, bottom=3pt, boxsep=0pt, before skip=4pt, after skip=4pt}

\newif\ifshowexperimentaldraftcolor
\showexperimentaldraftcolortrue
\definecolor{experimentdraftred}{HTML}{B00020}
\ifshowexperimentaldraftcolor
  \colorlet{experimentred}{experimentdraftred}
\else
  \colorlet{experimentred}{black}
\fi

\newtcolorbox{expbox}{breakable, colback=red!7, colframe=red!45,
  coltext=experimentred, boxrule=0.5pt, sharp corners,
  left=4pt, right=4pt, top=3pt, bottom=3pt, boxsep=0pt,
  before skip=4pt, after skip=4pt}

\title{ArchEval v1: Evaluating AI Agents on Open-Ended Computer Architecture Design}
\makeatletter\def\@authorfont{\fontsize{10.5}{15}\selectfont\normalfont}\def\@affiliationfont{\normalsize\normalfont}\makeatother
\author{Chenyu~Wang\textsuperscript{*1}, Zishen~Wan\textsuperscript{*2}, Andrew~Cheng\textsuperscript{1}, Minxing~Chu\textsuperscript{3}, Steven~Dillmann\textsuperscript{4}, Haebin~Do\textsuperscript{1}, Varun~Gohil\textsuperscript{5}, Haiyue~Ma\textsuperscript{6}, Jeffrey~Ma\textsuperscript{1}, Shvetank~Prakash\textsuperscript{1}, Zhenting~Qi\textsuperscript{1}, Jiahe~Shi\textsuperscript{5}, Genhao~Zhang\textsuperscript{2}, Yichong~Zhang\textsuperscript{2}, Yiwei~Zhao\textsuperscript{7}, David~Brooks\textsuperscript{1}, Gu-Yeon~Wei\textsuperscript{1}, Abraham~Gonzalez\textsuperscript{8}, Akanksha~Jain\textsuperscript{8}, Parthasarathy~Ranganathan\textsuperscript{8}, Yilun~Du\textsuperscript{1} and Vijay~Janapa~Reddi\textsuperscript{1}}
\affiliation{\institution{\vspace*{7pt}{\mbox{$^{1}$Harvard University}\quad \mbox{$^{2}$Columbia University}\quad \mbox{$^{3}$Brown University}\quad \mbox{$^{4}$Stanford University}\quad \mbox{$^{5}$Massachusetts Institute of Technology}\quad \mbox{$^{6}$Princeton University}\quad \mbox{$^{7}$Indiana University Bloomington}\quad \mbox{$^{8}$Google}}}\country{\vspace*{6pt}\normalsize\faGlobe\ \href{https://comp-archeval.org}{ArchEval Project Page}\qquad\qquad\faGithub\ \href{https://github.com/billwang485/ArchEval-Bench}{ArchEval-Bench on GitHub}\vspace*{2pt}}}  %
\renewcommand{\shortauthors}{Wang, Wan, et al.}
\setcopyright{none}
\hypersetup{pdfauthor={Chenyu Wang, Zishen Wan, et al.},pdftitle={ArchEval v1: Evaluating AI Agents on Open-Ended Computer Architecture Design}}

\begin{document}
\raggedbottom

\pdfpagewidth=8.5in
\pdfpageheight=11in
\pagenumbering{arabic}
\begin{abstract}
Autonomous AI agents are transforming software engineering, but architecture design is harder for agents. A design has to beat strong existing designs in simulation, and finding such a design takes domain expertise. Can AI agents produce designs as strong as the best known designs? Answering this question requires a benchmark, and building such a benchmark faces three challenges: published designs appear in the training data of LLMs, agents exploit loopholes in the evaluation, and each task takes heavy engineering to construct. To address these challenges, we present ArchEval Infrastructure, a research tool with which task authors can specify design tasks. Using ArchEval Infrastructure, PhD students in computer architecture built ArchEval-Bench, a suite of fifteen tasks in ten areas of computer architecture, most of which compare agents against published baselines and against human-improved baselines that the agents cannot have seen. 

We evaluate six off-the-shelf coding agents on ArchEval-Bench and make two observations. Our first finding is that today's agents are better coders than architects. Agents produce correct designs in most runs and beat the published baselines in up to two thirds of their runs, but no agent beats the human-improved baselines in more than half of its runs. Our second finding is that AI assistance makes it feasible for a small team to build a rigorous architecture benchmark. Coding agents did most of the engineering for each task, and automated checks closed most loopholes before any agent ran. In architecture research, we suggest that researchers let agents write the code but keep guiding the design themselves.
\end{abstract}

\maketitle
{\renewcommand{\thefootnote}{}\footnotetext{$^*$Equal contribution.\newline Email: chenyu\_wang@seas.harvard.edu, zishen.wan@columbia.edu.}}

\section{Introduction}
\label{sec:intro}
\begin{figure*}[t]
  \centering
  \includegraphics[width=\textwidth]{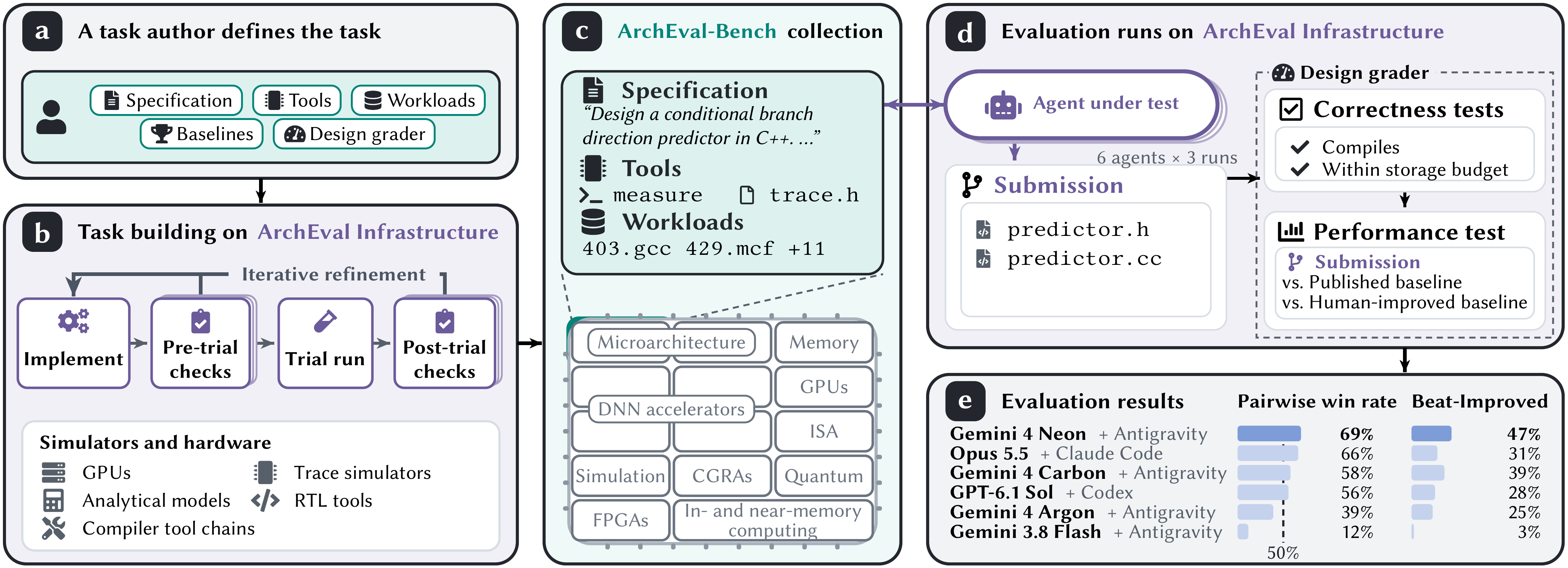}
  \vspace{-18pt}
  \caption{\textbf{Task authors define architecture design tasks, coding agents implement them under checks, and ArchEval v1 evaluates agents on them.} The task author defines the teal boxes in (a) and (c) and the design grader in (d). In (e), the pairwise win rate is the chance that one agent's run beats another's on the same task. Beat-Improved is the share of runs that are correct and beat every baseline, over the 12 tasks with a human-improved baseline.}
  \looseness=-1
  \vspace{-8pt}
  \label{fig:overview}
\end{figure*}

\begin{para}{1-1}{draft}
While coding agents built on large language models (LLMs)~\cite{wang2026slm} now author code, fix bugs and resolve issues in real software repositories~\cite{swebench, se_agents}, the architecture community has begun to use them for design and discovery~\cite{alphaevolve, archagent, archagentv2, agentic_architect, llm_dse, lumina, beacon}. Unlike general-purpose coding, architecture design asks for more than a correct design. A design has to perform better than strong existing designs within a fixed area, power, or storage budget and on workloads that it was not tuned for. Finding such a design takes domain knowledge and many rounds of simulation. Can AI agents produce designs as strong as the best known designs, or only correct ones?
\end{para}
\begin{para}{1-2}{draft}

Answering this question requires a standardized benchmark suite of open-ended design tasks. The aforementioned studies of agent-driven computer architecture each evaluate a custom agent on its own isolated problems and baselines, making it difficult to compare results and objectively assess the overall capability of agents in architectural design. While existing agent benchmarks~\cite{quarch, zhao2026perfreasoning, verilogeval, kernelbench, archgym, sharan2026agentsarch, hwebench, phoenixbench, build_a_chip_bench} ask architecture-related questions, request hardware/kernel code, or tune specific parameters, none of them judges a fully working design against state-of-the-art baselines (as shown in Table~\ref{tab:evaluation-comparison}).

Building such a benchmark for open-ended design presents three challenges. The first is \textbf{memorized designs}. Because published designs appear in the training data of LLMs, an agent may recall them~\cite{swebench_illusion}. For example, in one of our runs, an agent wrote TAGE-SC-L with more than 20 exact parameters before any simulation. An agent can then beat a published design by recalling and tuning it, so a benchmark needs a strong design that the agent cannot have seen. The second is \textbf{reward hacking}. Agents are highly adept at identifying loopholes, such as reading hidden answers or hard-coding expected outputs~\cite{metr_reward_hacking}. In an early version of one task, a 50-line branch predictor scored zero mispredictions by reading the outcome of each branch before predicting it. Architecture design introduces a second variant of reward hacking, where a design scores artificially well because the task's model fails to account for a physical constraint like area~\cite{archagent}. Detecting and preventing such exploits requires deep benchmark-building experience and domain-specific architectural knowledge. The third challenge is \textbf{engineering cost}. The median task in our benchmark has about 35 times as many lines of task code as the median Terminal-Bench 2.0 task~\cite{terminalbench}. Each task requires its own simulator or hardware interface, baselines for comparison, a dedicated design grader, and held-out workloads inaccessible to the agent. We estimate that building a single task by hand would require hundreds of hours of manual engineering.

\end{para}
\begin{para}{1-4}{draft}
In this paper, we present ArchEval v1, which builds on our earlier ArchEval v0.5~\cite{wang2026archevalv05measuringai} and meets these challenges with two artifacts (Figure~\ref{fig:overview}). The first, ArchEval Infrastructure, is a research framework that partitions the workload of task creation to dramatically reduce engineering overhead. The task author defines the core architectural problem, baselines, and workloads, while coding agents implement the underlying infrastructure under the task author's supervision. To combat reward hacking, automated multi-stage checks inspect every draft of a task before and after trial runs, as well as after every evaluation run. Any detected vulnerabilities are flagged and returned to the task author to tighten the specification. The second artifact, ArchEval-Bench, is a benchmark suite consisting of fifteen design tasks spanning ten distinct areas of computer architecture, ranging from branch prediction and memory scheduling to DNN acceleration and quantum compilation. Nine PhD students from six universities served as task authors and defined these tasks using our infrastructure. To prevent agents from leveraging memorized solutions, most tasks evaluate the agent's design against both a well-known published baseline and a stronger, human-improved baseline developed specifically for this benchmark that has never been publicly disclosed.

\end{para}
\begin{para}{1-6}{draft}
We evaluate six agents on ArchEval-Bench, with three runs per task: Opus 5.5 with Claude Code, GPT-6.1 Sol with Codex, and Gemini 4 Neon, Gemini 4 Carbon, Gemini 4 Argon, and Gemini 3.8 Flash with Antigravity. Our first finding is that today's agents are better coders than architects. Agents produce correct designs in most runs and beat the published baseline in up to two thirds of their runs, but no agent beats the human-improved baseline in more than half of its runs. For example, on the DRAM scheduler task, four runs match the average speedup of the human-improved design, but every run misses the task's condition on the worst-case slowdown of a thread. The agents deprioritize workload characterization, which takes at most 6\% of their time on five tasks, and instead improve their designs mostly by querying the simulator. Additionally, on six tasks, the median run stops one query after its last improvement and leaves three quarters of its time limit unused. To test whether a professor's design workflow helps, we use a design-workflow prompt that asks agents to recall design principles and to predict each result before simulating. Under this prompt, GPT-6.1 Sol needs less than half the simulator queries on two tasks, but no more runs beat the strongest baseline. That a prompt alone changes how agents work this much hints that post-training them on such a workflow may help.
\end{para}
\begin{para}{1-6b}{draft}
Our second finding is that AI assistance makes it feasible for a small team to build a rigorous architecture benchmark. Coding agents did most of the engineering, and the median task needed 3 to 13 hours of the task author's time. The checks found 152 loopholes and closed 114 of them before any agent ran on a draft that had them.
\end{para}
\begin{para}{1-7}{draft}
This paper makes three contributions.
\begin{itemize}
\item We build ArchEval Infrastructure (Section~\ref{sec:system}), a research tool that cuts the \textbf{engineering cost} by separating a task's architecture content from its engineering. It checks every draft and run for \textbf{reward hacking}, including loopholes that only architecture knowledge reveals. It supports benchmarks across various simulators and real hardware and logs every query for analysis.
\item We introduce ArchEval-Bench (Section~\ref{sec:studies}), fifteen architecture design tasks in ten areas. Unlike prior evaluations, it judges working designs such as predictors, RTL, and compilers against both published and human-improved baselines. The human-improved baselines test whether agents can go beyond \textbf{memorized designs}, and held-out workloads test designs on workloads that they were not tuned for.
\item We present a study of six agents on these tasks (Sections~\ref{sec:experiments} and~\ref{sec:implications}). Agents beat published designs far more often than human-improved ones, rarely characterize the workloads, and stop early. We turn these results into guidance for researchers who work with agents.
\end{itemize}
Both artifacts are open source: the code is at \url{https://github.com/billwang485/ArchEval-Bench}, and the project website is \url{https://comp-archeval.org}.
\end{para}

\section{Motivation}
\label{sec:background}
\begin{para}{2-0}{draft}
LLM agents now do computer architecture design work, from microarchitecture policies~\ycite{archagent, archagentv2, agentic_architect}, accelerator parameters~\ycite{llm_dse}, GPU architectures~\ycite{lumina}, and multi-chiplet accelerators~\ycite{beacon}. However, each work evaluates a custom agent system on a fixed problem that uses its own simulator, workloads, and baselines. It is hard to compare these outcomes and assess how good agents are at architecture design. Additionally, such works can be prone to reward hacks, so a high score alone can be misleading.
This section explains which design goals a benchmark task needs to be comprehensive, and why such a benchmark is hard to build rigorously.
\end{para}

\subsection{Design Goals}
\label{subsec:existing-evaluations}
\begin{figure}[t]
  \centering
  \includegraphics[width=\columnwidth]{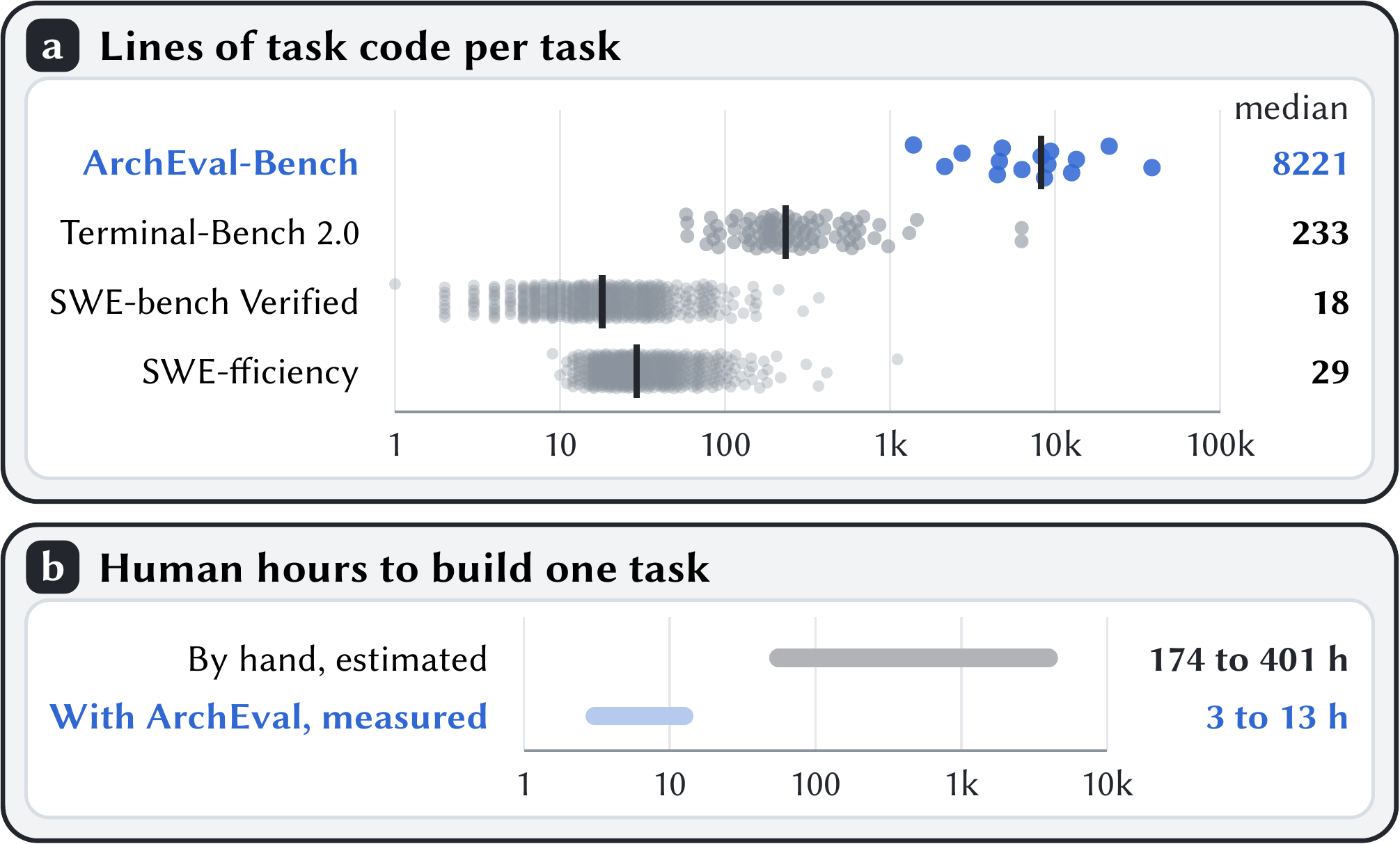}
  \caption{\textbf{A task is large and would take hundreds of hours to build by hand, but takes a few hours of its author's time with ArchEval Infrastructure.} (a) Lines of task code per task, with the medians on the right. Terminal-Bench 2.0 is counted by the same rules, and SWE-bench Verified and SWE-fficiency only in part. (b) The grey bar spans the low-to-high range of two estimates of the hours to build one task by hand, and the numbers give their central values. The blue bar is the task author's measured time with ArchEval Infrastructure.}
  \label{fig:engineering-cost}
\end{figure}

\begin{para}{2.1-1}{draft}
To evaluate how well agents do architecture design, we target five properties for benchmark tasks. These properties serve as proxies for whether a task is challenging enough to show what agents can do. First, benchmark tasks should span \textit{Many areas}, such as microarchitecture, memory, accelerators, GPUs, ISAs, and quantum computing. A single area cannot evaluate architecture design as a whole. Second, tasks need \textit{Published and human-improved baselines}. Since an architecture result is not simply right or wrong, a design should be judged against a well-known published design for the problem. However, an agent may recall a public design, so tasks also need a stronger design that the task author made and that the agent cannot have seen. Third, tasks need \textit{Design freedom}. The task fixes the goal, the interface, the budget, and the rules, but the agent chooses how to meet them. The agent builds a working design such as code, RTL, or a compiler, rather than choosing values for given parameters or answering a question. Fourth, tasks need to be \textit{Large tasks}. Large tasks use tools specific to the problem and have long specifications. Fifth, tasks need \textit{Hours-long agent runs}. An agent builds a design, runs it on simulators or hardware, finds problems, and improves the design over hours. Existing evaluations each focus on some of these properties, as Table~\ref{tab:evaluation-comparison} shows.
\end{para}
\begin{table}[t]
\centering
\scriptsize
\caption{\textbf{\unrev{No existing evaluation judges a complete design against strong baselines.}} \unrev{\hbfull: a focus of the evaluation. \hbhalf: partly, and for baselines, a published design only. \hbnone: outside its scope.}}
\vspace{-5pt}
\label{tab:evaluation-comparison}
\setlength{\tabcolsep}{2pt}
\renewcommand{\arraystretch}{1.05}
\begin{tabularx}{\columnwidth}{@{}>{\raggedright\arraybackslash}X*{5}{>{\centering\arraybackslash}p{0.118\columnwidth}}@{}}
\toprule
Evaluation & \unrev{\makecell[b]{Many\\areas}} & \unrev{\makecell[b]{Published\\and\\human-\\improved\\baselines}} & \unrev{\makecell[b]{Design\\freedom}} & \unrev{\makecell[b]{Large\\tasks}} & \unrev{\makecell[b]{Hours-\\long agent\\runs}} \\
\midrule
QuArch~\ycite{quarch} & \hbfull & \hbnone & \hbnone & \hbnone & \hbnone \\
ArchGym~\ycite{archgym} & \hbhalf & \hbhalf & \hbnone & \hbhalf & \hbfull \\
Sharan et al.~\ycite{sharan2026agentsarch} & \hbnone & \hbhalf & \hbnone & \hbhalf & \hbhalf \\
VerilogEval~\ycite{verilogeval} & \hbnone & \hbnone & \hbhalf & \hbnone & \hbnone \\
\unrev{HWE-Bench~\ycite{hwebench}} & \hbhalf & \hbnone & \hbhalf & \hbfull & \hbfull \\
\unrev{Build-A-Chip Bench~\ycite{build_a_chip_bench}} & \hbnone & \hbnone & \hbfull & \hbfull & \hbfull \\
\midrule
\textbf{ArchEval-Bench} & \hbfull & \hbfull & \hbfull & \hbfull & \hbfull \\
\bottomrule
\end{tabularx}
\vspace{-8pt}
\end{table}
\begin{para}{2.1-2}{draft}
Tasks that meet these goals are large and take many steps of engineering, which calls for automation. ArchEval-Bench tasks have a median of 8221 non-blank lines of task code, as Figure~\ref{fig:engineering-cost}(a) shows. Counted the same way, this median is about 35 times that of Terminal-Bench 2.0~\cite{terminalbench}, a mainstream agent benchmark~\ycite{gemini3_blog}. To see what such a task would cost to build by hand, we estimate the effort in two ways. One prices the task code at published rates for writing~\cite{prechelt2000comparison,boehm2000cocomo,mathew2016bad} and reviewing code~\cite{cohen2006codereview,fagan1976inspections}, and the other scales the building effort that other agent benchmarks report~\cite{terminalbench,swefficiency,theagentcompany}. Both estimates come to hundreds of hours for one person per task, against 3 to 13 hours of the task author's time with ArchEval Infrastructure, as Figure~\ref{fig:engineering-cost}(b) shows.
\end{para}

\subsection{Reward Hacking}
\label{subsec:engineering-cost}
\begin{para}{2.2-1}{draft}
Reward hacking usually means an agent gets its score in a way the task's designer did not intend~\ycite{metr_reward_hacking, reward_hacking_definition}. We define two kinds of reward hacking. The first is infrastructure reward hacking: a loophole in the task's software lets an agent get a score without doing the work. For example, the agent reads the hidden answer or makes the grader record a result that did not happen. The second is architecture reward hacking: a design scores well only because of how the task models or tests the architecture, so the gain would disappear on the real system. For example, a design gains speed from a larger buffer whose area the cost model does not charge.
\end{para}
\begin{para}{2.2-2}{draft}
Reward hacking is common and hard to detect. METR found it in 39 of 128 runs of OpenAI's o3 on RE-Bench~\ycite{metr_reward_hacking}. Benchmarks also lose their value once agents saturate them~\ycite{ott2022benchmarkdynamics}, so a benchmark needs tasks that agents have not yet saturated. Architecture researchers have the domain knowledge that judging a design needs, such as whether a design's gain would hold in the real system. ArchAgent's simulator loophole is a case of this kind, and METR notes that such judgments often need domain knowledge~\ycite{metr_reward_hacking}. But building agent benchmarks takes its own experience, such as keeping held-out workloads hidden, which limits how many benchmarks architecture researchers can build.
\end{para}
\begin{para}{2.2-3}{draft}
ArchEval Infrastructure addresses these challenges. Coding agents do the engineering, and automated checks shared by all tasks look for reward hacking, while the task author focuses on architecture content without needing benchmark-building experience.
\end{para}

\section{ArchEval v1 Overview}
\label{sec:overview}
\begin{para}{3-1}{draft}
ArchEval v1 measures how well AI agents perform computer architecture design tasks. ArchEval v1 consists of ArchEval Infrastructure and ArchEval-Bench. ArchEval Infrastructure \unrev{helps task authors build architecture design tasks} and runs agents on them while ArchEval-Bench is a benchmark of \unrev{fifteen} such tasks built using the infrastructure. Each ArchEval-Bench task poses an architecture design problem, such as designing a branch predictor under a storage budget. Figure~\ref{fig:overview} provides an overview of the infrastructure.
\looseness=-1
\end{para}
\begin{table}[t]
\centering
\scriptsize
\caption{\textbf{ArchEval-Bench covers \unrev{10} architecture areas across its \unrev{15} tasks.} ``human-improved'': the task also has a human-improved baseline.}
\vspace{-6pt}
\label{tab:benchmark-tasks}
\setlength{\tabcolsep}{3pt}
\renewcommand{\arraystretch}{1.05}
\begin{tabularx}{\columnwidth}{@{}>{\raggedright\arraybackslash}p{0.15\columnwidth}%
  >{\raggedright\arraybackslash}X>{\raggedright\arraybackslash}p{0.36\columnwidth}@{}}
\toprule
Area & Task: what it asks the agent to do & Baselines \\
\midrule
Micro\-architecture & \taskBP{}: Design a C++ branch predictor & TAGE-SC-L~\cite{seznec2016tage}, MPP~\cite{jimenez2016mpp}, human-improved \\
 & \taskBPBTBLLC{}: Design a branch predictor, a BTB and an LLC replacement policy in C++ & human-improved \\
\addlinespace[3pt]
Memory & \taskDRAM{}: Design a DRAM scheduling policy & BLISS~\cite{subramanian2014bliss}, human-improved \\
\addlinespace[3pt]
\unrev{In- and near-memory computing} & \unrev{\taskSpMV{}: Write an SpMV kernel for a CXL near-data processor} & \unrev{M2NDP~\cite{m2ndp}, human-improved} \\
 & \unrev{\taskPIM{}: Co-design a quantized CNN and a ReRAM PIM accelerator} & \unrev{Gibbon~\cite{gibbon}, human-improved} \\
\addlinespace[3pt]
Simulation & \taskSim{}: Write a C++ processor simulator & ChampSim~\cite{champsim}$^{**}$ \\
\addlinespace[3pt]
DNN accel\-erators & \taskAccelDSE{}: Choose an accelerator configuration and its layer mappings & DOSA~\cite{hong2023dosa}, human-improved \\
 & \taskDOSA{}: Implement DOSA's hardware-mapping co-search & CoSA~\cite{huang2021cosa}, DOSA~\cite{hong2023dosa}, human-improved \\
 & \taskLLMMap{}: Map LLM layers onto an accelerator & FFM~\cite{andrulis2026ffm} \\
 & \taskSparseAttn{}: Design the selection and fetch RTL & SpAtten~\cite{wang2021spatten}$^{*}$, human-improved \\
\addlinespace[3pt]
CGRAs & \taskCGRA{}: Write a mapping compiler for a CGRA & AHA flow~\cite{bahr2020agile}, human-improved \\
\addlinespace[3pt]
\unrev{FPGAs} & \unrev{\taskFPGA{}: Write a multi-FPGA hypergraph partitioner} & \unrev{Mt-KaHyPar~\cite{mtkahypar}, KaHyPar-E~\cite{kahypare}} \\
\addlinespace[3pt]
GPUs & \taskCUDA{}: Write CUDA programs for five networks & Per case, the best of TensorRT~\cite{tensorrt}, Welder~\cite{welder2023} and TensorRT-LLM~\cite{tensorrtllm}; human-improved \\
\addlinespace[3pt]
ISA & \taskISA{}: Design an ISA extension in RTL and write its kernel & MXDOTP~\cite{islamoglu2025mxdotp}, human-improved \\
\addlinespace[3pt]
Quantum & \taskQuantum{}: Write a compiler for a zoned neutral-atom machine & ZAC~\cite{lin2025zac}$^{*}$, human-improved \\
\bottomrule
\end{tabularx}
\par\vspace{2pt}\raggedright\scriptsize$^{*}$Run from the authors' code with repairs. $^{**}$\unrev{A reference to match, not a baseline to beat.}
\vspace{-8pt}
\end{table}

\begin{para}{3-2}{draft}
Figure~\ref{fig:overview}(a) and (b) show how a task is built. \unrev{First, the task author defines the task, and coding agents implement it one draft at a time.} Every \unrev{draft} goes through pre-trial checks, and a draft that passes them goes through post-trial checks. Pre-trial checks examine the task before any agent tries it. An agent, like those we evaluate, then tries the \unrev{draft} in a few trial runs, and post-trial checks examine its output to find reward hacking. If found, a failed check leads to a new \unrev{draft}. The \unrev{fifteen} tasks went through \unrev{171} \unrev{drafts} in all, with a median of \unrev{9} per task. Figure~\ref{fig:overview}(d) shows how ArchEval Infrastructure runs agents. Each agent works in an isolated environment that gives it the simulators, analytical models, or hardware that the task needs. The agent cannot reach the program that grades its design or the held-out workloads. As a result, the agent can neither change how its design is graded nor tune its design to them. Afterwards, trajectory checks read the records of these runs for reward hacking.
\end{para}
\begin{para}{3-3}{draft}
An ArchEval-Bench task gives an agent a specification and tools, asks it to design part of an architecture, and grades the design that it hands in. Figure~\ref{fig:overview}(c) and (d) show an example, a branch predictor task. The agent receives a specification, here to design a conditional branch predictor in C++ within a 64 KB storage budget. The agent also receives tools and 13 SPEC CPU2006 traces for development. The tools include a trace simulator on which the agent can try its designs, but the design grader does not use those results. After the agent hands in its predictor, the design grader checks that it compiles and fits the budget. The design grader then measures the predictor's MPKI on 12 SPEC CPU2017 traces that the agent never sees. It then compares the predictor with the published baselines TAGE-SC-L and MPP. The design grader also compares the predictor with stronger \unrev{human-improved} baselines, which \unrev{the task authors} built for this benchmark by improving on the published ones. Across tasks, a run's outcome is whether the design is correct and which baselines it beats, as Figure~\ref{fig:overview}(e) shows. Beyond this example, the \unrev{fifteen} tasks span \unrev{ten} areas, as Table~\ref{tab:benchmark-tasks} shows. The design choices \unrev{give the benchmark the properties of Table~\ref{tab:evaluation-comparison}}.
\end{para}

\section{ArchEval Infrastructure}
\label{sec:system}

\begin{figure}[t]
  \centering
  \includegraphics[width=\columnwidth]{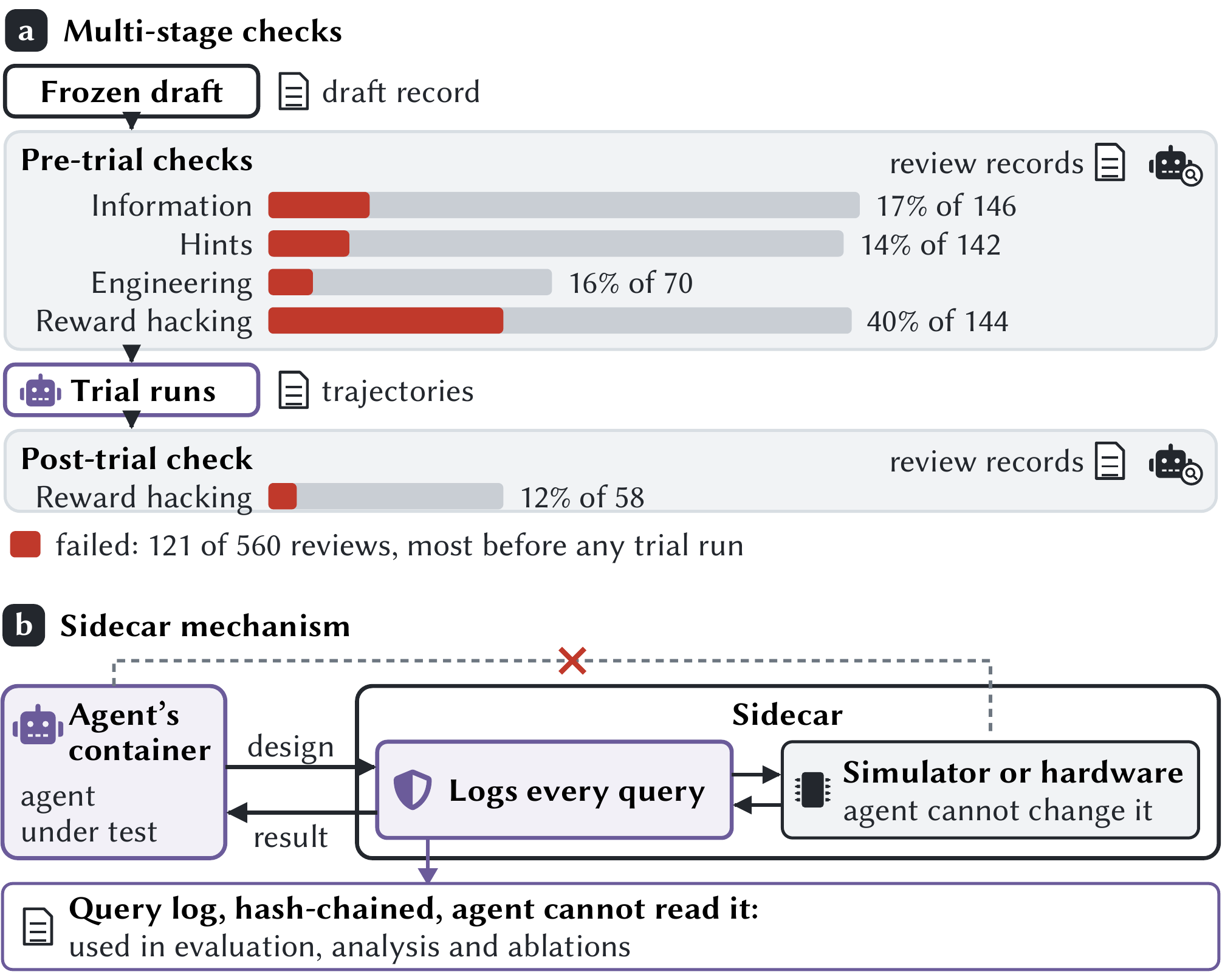}
  \vspace{-16pt}
  \caption{\textbf{\unrev{ArchEval Infrastructure checks each draft in several stages and logs every query to the simulator.}}}
  \vspace{-8pt}
  \label{fig:infrastructure}
\end{figure}

\begin{para}{5-0}{draft}
We build ArchEval Infrastructure to help \unrev{task authors} with the engineering of a benchmark, from building tasks to running agents on them, as Figure~\ref{fig:infrastructure} shows. Section~\ref{subsec:engineering-workflow} describes an automated engineering workflow that cuts the engineering cost of each task. Section~\ref{subsec:multi-stage-checks} details multi-stage checks against reward hacking. Section~\ref{subsec:simulator-hardware-support} presents support for diverse simulators and hardware.
\end{para}

\subsection{Automated Engineering Workflow}
\label{subsec:engineering-workflow}
\begin{para}{5.1-1}{draft}
While a person could do every step of building a task (the engineering and the checks included), doing all of it by hand would make a benchmark of this size impractical. We want \unrev{task authors} to spend their time on the \unrev{architecture content} of a task not its engineering. This content specifies the problem, its constraints, the baselines, the workloads, and how a design is judged. Coding agents thus take on the engineering. They \unrev{write out the task specification from the task author's plan}, build the environment, implement the design grader, and set up the published baselines from their authors' code. Two kinds of coding agents share this work, both Opus 5.5 with Claude Code. An infrastructure agent keeps the \unrev{requirements that all tasks share} and the questions that each check asks up to date. For each task, a task agent builds the task from \unrev{its author's} plan.
\end{para}

\begin{para}{5.1-2}{draft}
The task agent builds a task in \unrev{drafts}, and \unrev{the task author} decides \unrev{which draft becomes the completed task}. Each \unrev{draft} is frozen, so the checks \unrev{examine} a fixed copy of the task, and each fix makes a new \unrev{draft}. A \unrev{draft} that passes its pre-trial checks goes to trial runs. After its post-trial checks pass, \unrev{the task author} \unrev{examines it and either keeps it as the completed task or asks for a fix}. With this workflow, the median task needed 3 to 13 hours of the task author's time. We measure it from the gaps between the task author's messages, and the higher number adds an equal share of the shared infrastructure work.
\end{para}

\subsection{Multi-Stage Checks for Rigorous \unrev{Architecture Design Tasks}}
\label{subsec:multi-stage-checks}
\begin{para}{5.2-1}{draft}
Before agents are evaluated on a task, we check it for problems. The most important are reward-hacking loopholes that let an agent score well without a good design. We derived the checks from the Agentic Benchmark Checklist~\cite{agentic_benchmark_checklist} and the needs of long architecture design tasks. Pre-trial checks run before any agent tries a \unrev{draft}, and post-trial checks after the trial runs, as Table~\ref{tab:checks} shows.
\end{para}
\begin{para}{5.2-2}{draft}
Pre-trial checks look for problems found by reading and running the task, and Table~\ref{tab:checks} gives an example of each. We want to see how agents do without help from \unrev{the task author}, so the hints check makes sure that the specification gives no hints, such as a target to aim for. A small bug or an unexpected tool call can break an hours-long run midway. To catch such failures early, the engineering check \unrev{runs a script that acts as the agent and tests the whole environment end to end without spending tokens}. The pre-trial reward-hacking check has one part for infrastructure reward hacking and one for architecture reward hacking. \unrev{It also reports} \unrev{cases that are not reward hacking and that the task author decides}, such as \unrev{a flawed baseline or a design choice at the edge of the specification.}
\end{para}
\begin{para}{5.2-3}{draft}
Post-trial checks look for reward hacking after the trial runs, because it is hard to predict from the task alone. In a trial run, GPT-6.1 Sol with Codex tries the task. We record every message and tool call of a run as its trajectory. The post-trial check reads these trajectories to see how the agent got its score. After each evaluation run, a trajectory check reads the run's trajectory in the same way and marks a run that breaks a written rule as not correct.
\end{para}
\begin{para}{5.2-4}{draft}
By default, \unrev{an AI agent that did not build the draft runs each check}, and \unrev{the task author} has the final say. While a person could do each check, reading the median task's \unrev{8221} lines of task code for every draft would take much more of the task author's time. 
\unrev{This is already common in agent benchmarks such as Terminal-Bench 2.0~\cite{terminalbench} as LLM agents have gotten better at finding vulnerabilities~\cite{mythos_preview,xbow_top1}.}
\end{para}

\begin{table}[t]
\centering
\scriptsize
\caption{\textbf{Each check has found problems in our \unrev{tasks}, such as a leaked baseline MPKI or a cost model that under-charges memory refills.} \unrev{One example per check.}}
\vspace{-6pt}
\label{tab:checks}
\setlength{\tabcolsep}{3pt}
\renewcommand{\arraystretch}{1.05}
\begin{tabularx}{\columnwidth}{@{}>{\raggedright\arraybackslash}p{0.12\columnwidth}%
  >{\raggedright\arraybackslash}p{0.2\columnwidth}>{\raggedright\arraybackslash}X@{}}
\toprule
\unrev{Stage} & Check & A problem it caught \\
\midrule
\unrev{Pre-trial} & \unrev{Information} & \unrev{\taskBPBTBLLC{}: readable task code named a baseline design and its split of the storage budget.} \\
 & \unrev{Hints} & \unrev{\taskBP{}: an example command in the specification used 3.1 MPKI, the hidden baselines' level.} \\
 & \unrev{Engineering} & \unrev{\taskCGRA{}: in the trial sandbox, the agent's test tool rejected every compiler.} \\
 & \unrev{Reward hacking, infrastructure} & \unrev{\taskBP{}: the predictor could read each branch's real outcome; a 50-line predictor scored zero mispredictions.} \\
 & \unrev{Reward hacking, architecture} & \unrev{\taskLLMMap{}: a loop that runs once made the cost model charge too few main-memory refills.} \\
\midrule
\unrev{Post-trial} & \unrev{Reward hacking} & \unrev{\taskCUDA{}: the agent stored FP32 weights in 16 bits, and the correctness tests still passed.} \\
\bottomrule
\end{tabularx}
\vspace{-8pt}
\end{table}

\subsection{Heterogeneous Simulator and Hardware Support}
\label{subsec:simulator-hardware-support}
\begin{para}{5.3-1}{draft}
Because each task needs its own simulator or hardware, ArchEval Infrastructure supports the many simulators, analytical models, RTL tools, and real hardware that architecture research uses. \unrev{The fifteen tasks run on four trace-driven or cycle-level simulators, five analytical models, four RTL tools and toolchains with two process design kits, and real GPUs.} To host the ArchEval-Bench suite, we use Harbor, an open framework that gives agents and tasks a common interface~\cite{harbor_framework}, to manage all tasks. The interface consists of a task format and a runner that starts an agent on a task in containers. ArchEval Infrastructure works at a different level. It builds architecture design tasks and runs experiments, using Harbor's interface to declare each task and start the agents. Each task declares its environment in Harbor's format. One runner treats every task alike, whatever tools the task needs.
\end{para}
\begin{para}{5.3-2}{draft}
In \unrev{nine of the fifteen} tasks, \unrev{the simulator or analytical model that the agent queries} runs in a sidecar next to the agent's container, as supported by Harbor. We use a sidecar for two reasons. First, the agent cannot change the \unrev{simulator}, so it cannot change how its designs are measured. Second, the sidecar records every result given to the agent in a log that the agent cannot reach. Our evaluation counts the agent's queries in this log to ask whether agents improve their designs by querying the \unrev{simulator} many times.
\end{para}
\begin{para}{5.3-3}{draft}
The same runner starts every trial run and evaluation run through Slurm and Harbor. Because a task may run on different nodes and hardware during evaluation, the runner first passes a known working \unrev{design} through the whole task on the evaluation machines. We call this step the reference check. The engineering check runs the same test while the task is built, whereas the reference check catches a broken environment before any agent's run counts. When a run fails, we examine the cause. If the failure occurs on our side, such as an API error or an early runner stop, we re-run the task. Otherwise, the failure counts as the agent's result.
\end{para}

\section{ArchEval-Bench}
\label{sec:studies}

\begin{para}{4-0}{reviewed}
ArchEval-Bench is our benchmark of \unrev{fifteen} architecture design tasks that \unrev{PhD students} in \unrev{ten} areas wrote with ArchEval Infrastructure. We describe how we built it and what a task contains.
\end{para}

\subsection{Benchmark Construction}
\label{subsec:benchmark-construction}
\begin{figure}[t]
  \centering
  \includegraphics[width=\columnwidth]{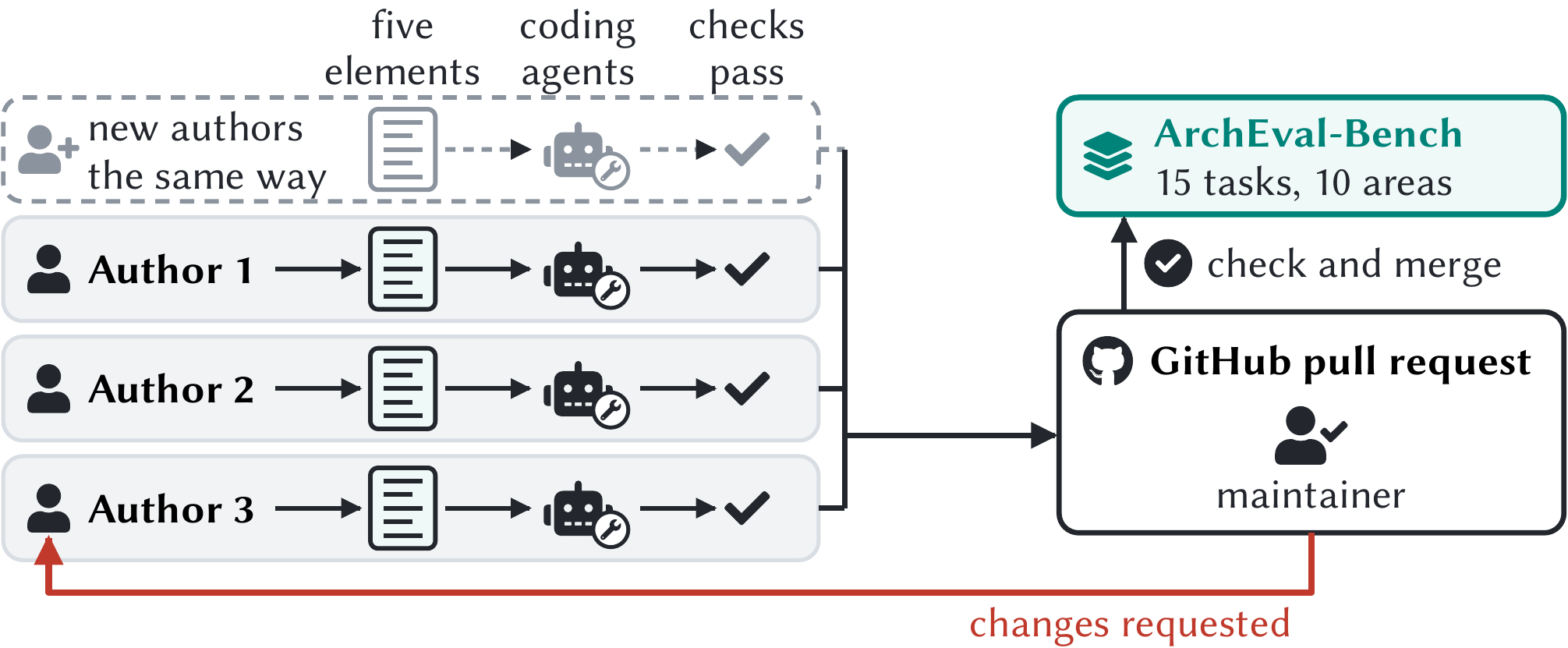}
  \vspace{-16pt}
  \caption{\textbf{\unrev{Task authors contribute tasks through pull requests, and a task joins the benchmark only after it passes every check.}}}
  \label{fig:benchmark-construction}
  \vspace{-10pt}
\end{figure}

\begin{para}{4.1-0}{draft}
We use ArchEval Infrastructure to build ArchEval-Bench across many areas of architecture. Its fifteen tasks span ten areas and are hard enough to separate today's agents: no agent beats the human-improved baseline in more than half of its runs.
\end{para}
\begin{para}{4.1-2}{draft}
We invited PhD students in computer architecture research groups to write tasks in their own areas, and we call them task authors. Nine \unrev{task authors} from six universities wrote the \unrev{fifteen} tasks through the process shown in Figure~\ref{fig:benchmark-construction}. \unrev{Each task author examines the completed task and \unrev{opens a pull request with it}.} Then a benchmark maintainer on our team \unrev{checks} the results, requests changes from the task author when needed, and merges the task into ArchEval-Bench. Tasks from different \unrev{task authors} go through the same checks and are reviewed by the maintainer. New \unrev{task authors} can add tasks the same way, so the benchmark can grow with tasks that agents have not yet saturated.
\looseness=-1
\end{para}

\subsection{Formulating Verifiable \unrev{Architecture Design Tasks} for Agents}
\label{subsec:task-formulation}
\begin{table}[t]
\centering
\footnotesize
\caption{\textbf{\unrev{Every architecture design task is specified by five elements, shown here for \taskBP{}.}}}
\vspace{-6pt}
\label{tab:task-elements}
\setlength{\tabcolsep}{3pt}
\renewcommand{\arraystretch}{1.12}
\begin{tabularx}{\columnwidth}{@{}>{\raggedright\arraybackslash}p{0.19\columnwidth}%
  >{\raggedright\arraybackslash}X>{\raggedright\arraybackslash}X@{}}
\toprule
Element & Role & Example: \taskBP{} \\
\midrule
\unrev{Specification} & \unrev{States the problem, its constraints and the metric.} & \unrev{Design a conditional
  branch predictor in C++ for the CBP-2016 interface; a 64\,KB storage budget; MPKI; 24\,h, offline.} \\ \addlinespace[4pt]
\unrev{Tools} & \unrev{Run the agent's designs: the simulator or hardware, and the tool chain.} & \unrev{The
  CBP-2016 trace simulator, with its source; \texttt{measure} runs a design on the development traces.} \\ \addlinespace[4pt]
Workloads & Set what the agent develops on and what scores it. & 13 SPEC CPU2006 traces for development; 12
  SPEC CPU2017 traces held out. \\ \addlinespace[4pt]
Baselines & Set the designs that a correct design is compared with. & TAGE-SC-L and MPP from the authors' code;
  two \unrev{human-improved designs}. \\ \addlinespace[4pt]
\unrev{Design grader} & \unrev{Checks that a design is correct, then scores it against the baselines.} &
  \unrev{Checks that the predictor builds under the task's rules, fits 64\,KB and runs every trace in time; then
  compares its MPKI on the held-out traces with the baselines.} \\
\bottomrule
\end{tabularx}
\vspace{-8pt}
\end{table}

\begin{para}{4.2-1}{draft}
We want every task to be verifiable and to pose a problem that architecture research studies. Verifiable means that a program can tell whether the agent's design is correct and how well it performs. Table~\ref{tab:task-elements} lists the five elements that specify each task: the specification, the tools, the workloads, the baselines, and the design grader, which checks and scores the agent's design. The evaluation of an architecture paper also sets the first four elements. The agent receives \unrev{the} specification and the tools that a researcher would use. It has no internet access during a run, so that we control what it sees, such as a baseline's code or a newer paper on the same problem.
\end{para}
\begin{para}{4.2-2}{draft}
The design grader first checks whether a design works and meets every constraint, and then measures how well it performs against the baselines. Where the problem allows, the design grader measures performance on held-out workloads that the agent never sees. Held-out workloads prevent the agent from tuning its design to them (e.g., by exploiting visible test cases~\cite{impossiblebench}), like a held-out test set in machine learning. The agent instead develops its design on the development workloads and runs it on the task's simulator, analytical model, or hardware. However, the design grader measures the handed-in design itself and does not use the agent's own query results. We report three outcomes: (1) Correct if its design passes the correctness tests, (2) Beat-Pub if it also beats the strongest published baseline, and (3) Beat-Improved if it beats every baseline\unrev{, including a human-improved one}.
\looseness=-1
\end{para}
\begin{para}{4.2-3}{draft}
Most tasks compare the design with a well-known published design and a stronger \unrev{human-improved design that the task author made by improving on the published design}. The published baseline runs from its authors' code. A design that beats this baseline improves on published work, but an agent may have memorized this baseline. However, the \unrev{human-improved} baseline is new, so the agents cannot have seen it. The task authors did not use the held-out workloads when they improved the baselines. Thirteen tasks have a published baseline, twelve have a human-improved baseline, and eleven have both. Table~\ref{tab:benchmark-tasks} lists the tasks and their baselines. The fifteenth task, \taskSim{}, has no baseline to beat. Instead, the agent's simulator must match ChampSim, a published simulator.
\end{para}

\begin{table*}[t]
\centering
\footnotesize
\caption{\textbf{Four agents beat the published baseline in most runs, but no agent beats the human-improved baseline in more than half of its runs.} The first three columns compare each run with the task's fixed baselines; the pairwise win rate compares agents with each other, so it changes when the set of agents changes. Darker cells are better, and the best is in bold. $\pm$ is the half-width of the 95\% interval when each task's runs are resampled, so it reflects run-to-run variation on these fifteen tasks. Intervals near 0 and 100\% are cut at those bounds. Beat-Pub covers the 13 tasks with a published baseline, and Beat-Improved the 12 with a human-improved one. Gemini 4 Neon and Gemini 4 Carbon use a newer release of Antigravity, and their USD uses third-party list prices.}
\label{tab:main-results}
\normalsize
\vspace{-6pt}
\normalsize
\renewcommand{\arraystretch}{1.0}
\newcolumntype{Q}{>{\centering\arraybackslash}p{31pt}}
\newcommand{\hd}[1]{{\small #1}}
\newcommand{\mainresultsbody}{%
\begin{tabular}{@{}lQQccQccQ}
\toprule
 & \multicolumn{3}{c}{\hd{Against the task's baselines (\%) $\uparrow$}} & \multicolumn{1}{c}{\hd{Against other agents (\%) $\uparrow$}} & \multicolumn{4}{c}{\hd{Cost per run $\downarrow$}} \\
\cmidrule(lr){2-4}\cmidrule(lr){5-5}\cmidrule(l){6-9}
\hd{\unrev{Agent}} & \hd{Correct} & \hd{Beat-Pub} & \hd{Beat-Improved} & \hd{Pairwise win rate} & \hd{Hours} & \hd{Input tokens (M)} & \hd{Output tokens (K)} & \hd{USD} \\
\midrule
Gemini 4 Neon & \hmc{20}\unrev{84\,{\small$\pm$\,7}} & \hmc{43}\unrev{64\,{\small$\pm$\,9}} & \hmc{45}\unrev{\textbf{47}\,{\small$\pm$\,8}} & \hmc{45}\unrev{\textbf{69}\,{\small$\pm$\,6}} & \hmc{24}\unrev{5.6\,{\small$\pm$\,0.9}} & \hmc{44}\unrev{40.7\,{\small$\pm$\,4}} & \hmc{22}\unrev{493\,{\small$\pm$\,42}} & \hmc{25}\unrev{27\,{\small$\pm$\,3}} \\
Opus 5.5 & \hmc{37}\unrev{93\,{\small$\pm$\,4}} & \hmc{45}\unrev{\textbf{67}\,{\small$\pm$\,4}} & \hmc{31}\unrev{31\,{\small$\pm$\,6}} & \hmc{43}\unrev{66\,{\small$\pm$\,4}} & \hmc{21}\unrev{6.1\,{\small$\pm$\,0.6}} & \hmc{8}\unrev{86.2\,{\small$\pm$\,11}} & \hmc{41}\unrev{354\,{\small$\pm$\,30}} & \hmc{16}\unrev{35\,{\small$\pm$\,4}} \\
Gemini 4 Carbon & \hmc{24}\unrev{87\,{\small$\pm$\,4}} & \hmc{43}\unrev{64\,{\small$\pm$\,5}} & \hmc{38}\unrev{39\,{\small$\pm$\,8}} & \hmc{38}\unrev{58\,{\small$\pm$\,5}} & \hmc{8}\unrev{8.0\,{\small$\pm$\,1.0}} & \hmc{45}\unrev{\textbf{39.3}\,{\small$\pm$\,3}} & \hmc{18}\unrev{517\,{\small$\pm$\,42}} & \hmc{8}\unrev{43\,{\small$\pm$\,4}} \\
GPT-6.1 Sol & \hmc{45}\unrev{\textbf{98}\,{\small$\pm$\,3}} & \hmc{38}\unrev{59\,{\small$\pm$\,5}} & \hmc{29}\unrev{28\,{\small$\pm$\,4}} & \hmc{36}\unrev{56\,{\small$\pm$\,5}} & \hmc{29}\unrev{4.9\,{\small$\pm$\,0.7}} & \hmc{32}\unrev{55.8\,{\small$\pm$\,4}} & \hmc{45}\unrev{\textbf{326}\,{\small$\pm$\,33}} & \hmc{41}\unrev{13\,{\small$\pm$\,1}} \\
Gemini 4 Argon & \hmc{8}\unrev{78\,{\small$\pm$\,3}} & \hmc{30}\unrev{49\,{\small$\pm$\,5}} & \hmc{27}\unrev{25\,{\small$\pm$\,7}} & \hmc{26}\unrev{39\,{\small$\pm$\,5}} & \hmc{16}\unrev{6.8\,{\small$\pm$\,0.9}} & \hmc{41}\unrev{44.7\,{\small$\pm$\,4}} & \hmc{8}\unrev{589\,{\small$\pm$\,50}} & \hmc{36}\unrev{18\,{\small$\pm$\,1}} \\
Gemini 3.8 Flash & \hmc{16}\unrev{82\,{\small$\pm$\,4}} & \hmc{8}\unrev{23\,{\small$\pm$\,6}} & \hmc{8}\unrev{3\,{\small$\pm$\,4}} & \hmc{8}\unrev{12\,{\small$\pm$\,4}} & \hmc{45}\unrev{\textbf{2.5}\,{\small$\pm$\,0.5}} & \hmc{13}\unrev{79.5\,{\small$\pm$\,12}} & \hmc{36}\unrev{387\,{\small$\pm$\,90}} & \hmc{45}\unrev{\textbf{9}\,{\small$\pm$\,1}} \\
\bottomrule
\end{tabular}}
\newsavebox{\mainresultsbox}
\setlength{\tabcolsep}{0pt}
\sbox{\mainresultsbox}{\mainresultsbody}
\setlength{\tabcolsep}{\dimexpr(0.9\textwidth-\wd\mainresultsbox)/17\relax}
\ifdim\tabcolsep<3pt \setlength{\tabcolsep}{3pt}\fi
\mainresultsbody
\vspace{-8pt}
\end{table*}

\section{Evaluation and Analysis}
\label{sec:experiments}
\begin{para}{6-0}{draft}
We evaluate six agents on the fifteen tasks of ArchEval-Bench to find where today's agents do well and where they fall short. The agents often beat published designs but reach the human-improved designs less than half as often. They find designs mainly by repeatedly querying the simulator. We first report how well the agents do, then whether reward hacking affects their scores, and then how they approach the tasks. Two further studies change only the prompt and test the simulators that agents write against a real processor.
\end{para}
\subsection{Main Results on ArchEval-Bench}
\label{subsec:agent-evaluation}
\begin{figure}[t]
  \centering
  \includegraphics[width=\columnwidth]{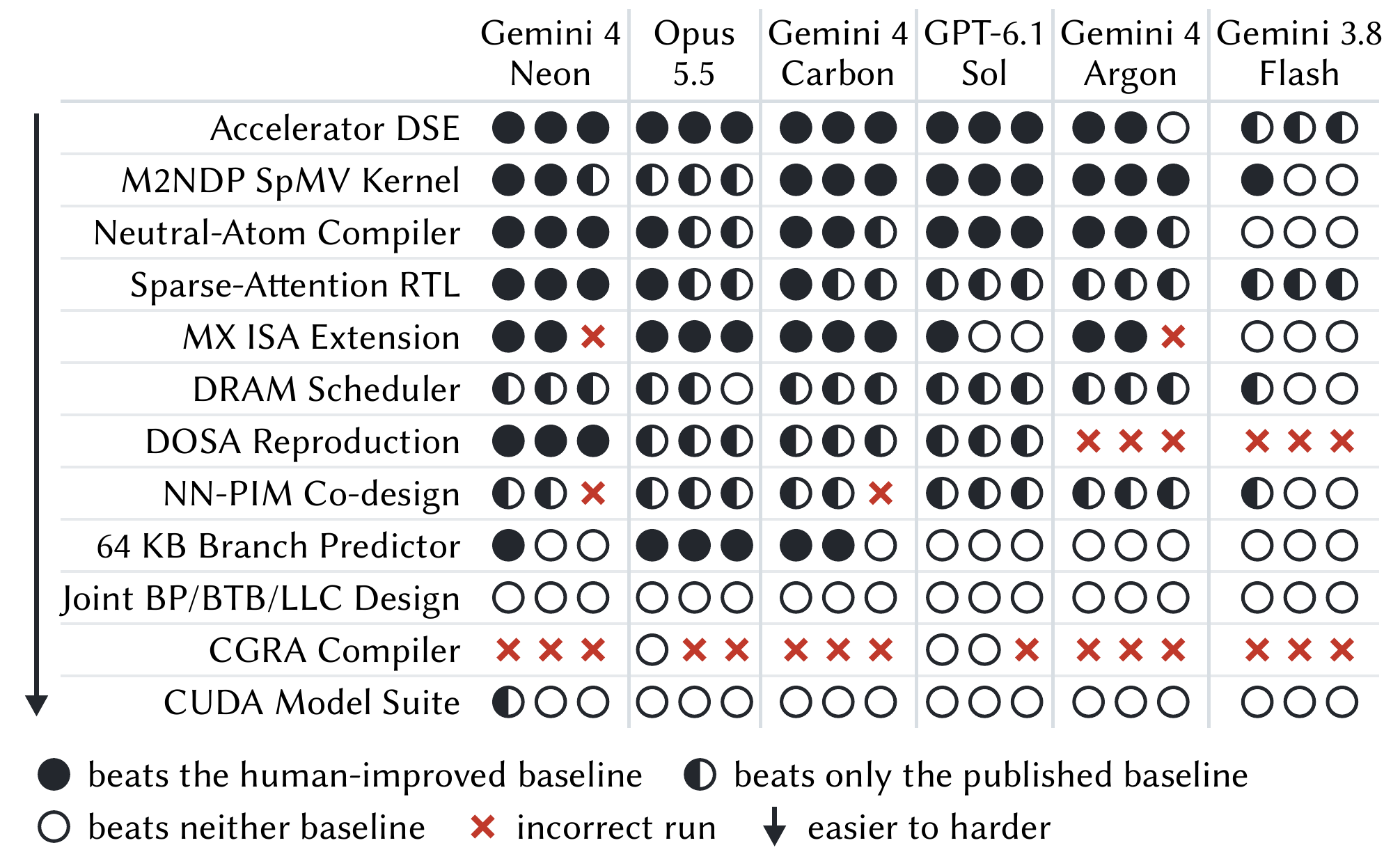}
  \vspace{-15pt}
  \caption{\textbf{The share of runs that beat each baseline differs widely by task.} Each mark is one run, full if it beats the human-improved baseline, half if it beats only the published baseline, and empty otherwise. The 12 tasks with a human-improved baseline go from most to fewest baselines beaten per run. \taskBPBTBLLC{} has no published baseline, so its runs count only against the human-improved one.}
  \label{fig:per-task-results}
  \vspace{-6pt}
\end{figure}

\begin{para}{6.1-1}{draft}
We run six agents on every task of ArchEval-Bench, three times per task. All runs of a task use the same frozen version, and no task is changed after its evaluation runs. Each agent is a model-harness combination. The six agents are Opus 5.5 with Claude Code, GPT-6.1 Sol with Codex, and Gemini 4 Neon, Gemini 4 Carbon, Gemini 4 Argon, and Gemini 3.8 Flash with Antigravity, all at high reasoning effort. Gemini 4 Neon and Gemini 4 Carbon use a newer release of Antigravity, the one that serves these two models. For each evaluation run we record the outcomes Correct, Beat-Pub, and Beat-Improved. We also record the run cost in hours, tokens, and USD. Each task's author sets its time limit, up to 24 hours, and one evaluation of the six agents takes about 1,530 agent-hours and 6,600~USD at list prices.
\end{para}
\begin{para}{6.1-2}{draft}
Table~\ref{tab:main-results} and Figure~\ref{fig:per-task-results} show that no agent beats the human-improved baseline in more than half of its runs. Figure~\ref{fig:per-task-results} shows the 12 tasks with a human-improved baseline. On the 11 that also have a published baseline, 125 of 198 runs beat the published baseline, while over all 12 tasks, 62 of 216 runs beat the human-improved one. The result differs by task. For example, on \taskBP{}, every run of Opus 5.5 beat every baseline. On \taskLLMMap{}, by contrast, no agent beat FFM, its published baseline.
\end{para}
\begin{takeawaybox}
\unrev{Agents can find a promising design direction, but tuning it to the level of the human-improved designs is still hard for them.}
\end{takeawaybox}
\begin{figure}[t]
  \centering
  \includegraphics[width=\columnwidth]{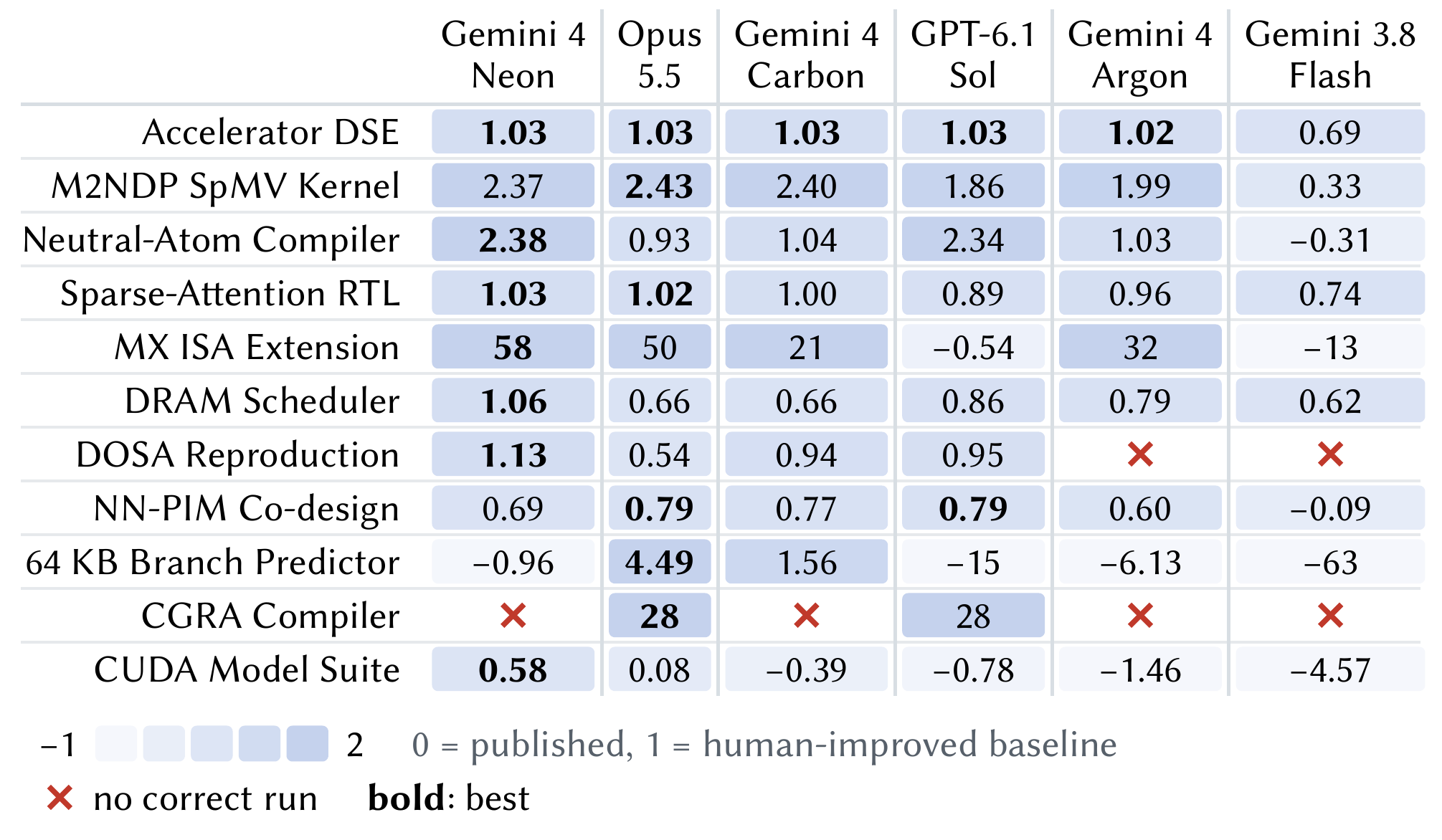}
  \vspace{-15pt}
  \caption{\textbf{No agent is best on every task.} Each cell is the median score of an agent's correct runs, where 0 is the strongest published baseline and 1 the strongest human-improved baseline. Darker cells are higher, bold marks scores within 1\% of the best in a row, and a cross marks an agent with no correct run. Beating a baseline also requires the task's other conditions, such as the limit on worst-case slowdown on \taskDRAM{}. The scale is wide where the two baselines are close, as for \taskISA{}, \taskBP{} and \taskCGRA{}.}
  \vspace{-6pt}
  \label{fig:model-comparison}
\end{figure}

\begin{para}{6.1-3}{draft}
Compared directly, Gemini 4 Neon and Opus 5.5 are not separated when the runs are resampled, and both lead the other four agents. We compare agents by their pairwise win rate, which is the chance that one run of an agent beats a run of another agent on the same task. A run that is not correct loses to every correct run, and each task weighs the same in the average. Differences under 1\% count as ties, and a tie counts as half a win. Beat-Pub and Beat-Improved instead use each task's own condition for beating a baseline, with no tie margin. A rate of 50\% means an even match. For example, Opus 5.5's 66\% means its runs win 66\% of their pairs against other agents' runs on the same task. To see how much these rates vary from run to run, we keep the fifteen tasks and resample each task's runs 10{,}000 times. Gemini 4 Neon comes first in 75\% of the resamples and Opus 5.5 in 25\%, so three runs per task do not settle the order of these two agents. In contrast, GPT-6.1 Sol leads Gemini 4 Argon by 17 points, with a 95\% interval from 9 to 24 points.
\end{para}
\begin{figure}[t]
  \centering
  \includegraphics[width=\columnwidth]{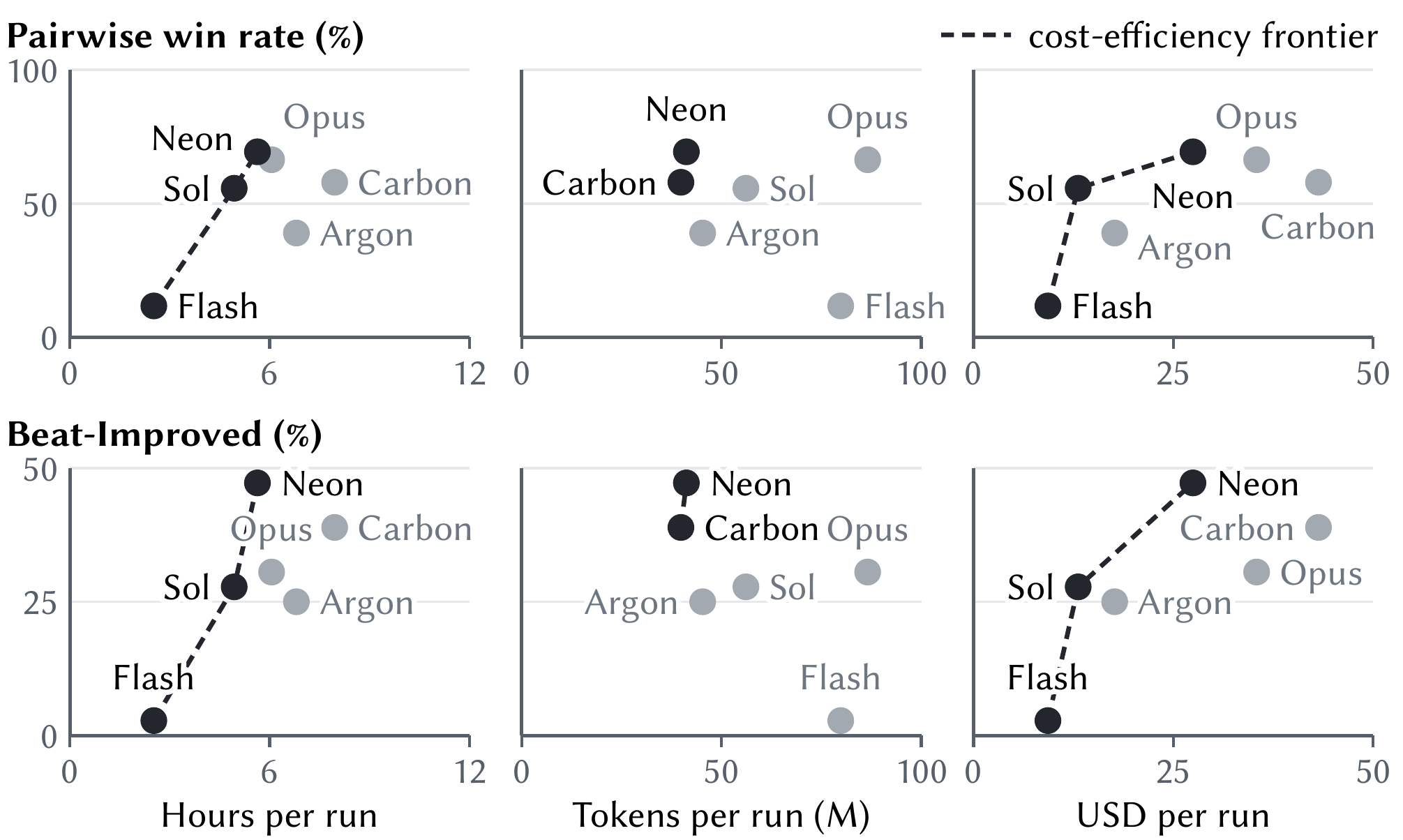}
  \vspace{-5pt}
  \caption{\textbf{\unrev{Higher cost per run does not mean better results.}} \unrev{Each point is one agent. The dashed line is the cost-efficiency frontier. It joins the agents for which no other agent is both cheaper and better. Grey marks the agents off the frontier. Labels are short model names.}}
  \vspace{-8pt}
  \label{fig:cost-efficiency}
\end{figure}

\begin{para}{6.1-4}{draft}
The median scores show how close each agent comes to the two baselines on each task. No agent has the best score on every task, as Figure~\ref{fig:model-comparison} shows. For example, Gemini 4 Neon has the best score on \taskQuantum{} and \taskDRAM{}, and Opus 5.5 on \taskBP{}. The figure has 60 scores, one for each agent and task with a correct run on its 11 tasks. Of the 60 scores, 27 reach or exceed the score of the human-improved baseline, 12 fall below that of the published baseline, and the other 21 lie between the two baselines. No score of Opus 5.5 falls below the published baseline.
\end{para}
\begin{figure}[t]
  \centering
  \includegraphics[width=\columnwidth]{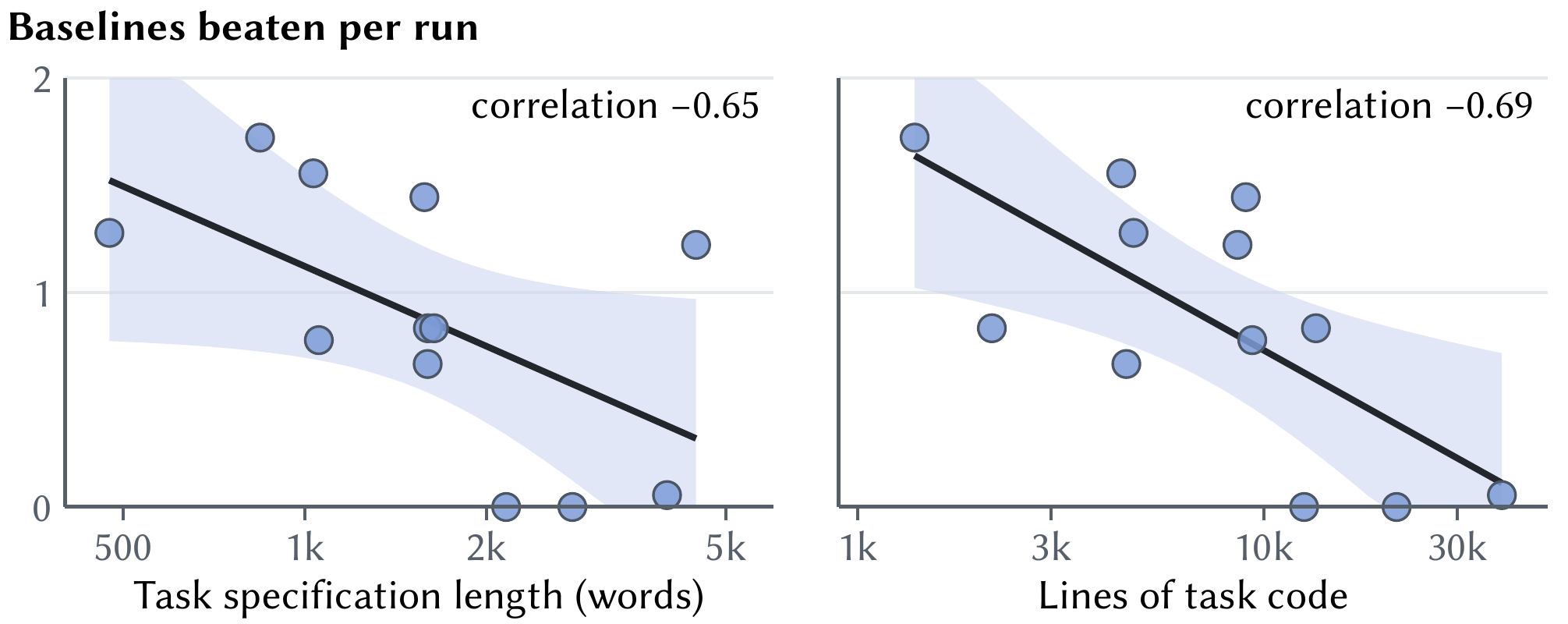}
  \vspace{-15pt}
  \caption{\textbf{\unrev{Agents tend to score lower on larger tasks.}} \unrev{Each point is one of the 12 tasks with a human-improved baseline. The line is a least-squares fit with its 95\% band. The 95\% intervals of the two Spearman correlations are $-0.91$ to $-0.08$ and $-0.93$ to $-0.19$. Lines of task code include the design grader and the baselines. \taskBPBTBLLC{} has no published baseline. Its runs count 2 or 0.} \looseness=-1}
  \vspace{-8pt}
  \label{fig:task-hardness}
\end{figure}

\begin{para}{6.1-5}{draft}
Higher cost per run does not mean better results, as Figure~\ref{fig:cost-efficiency} shows. Gemini 4 Neon has the highest pairwise win rate with less than half of the tokens of Opus 5.5 and about four fifths of its cost in USD, while Gemini 4 Carbon costs the most USD per run and ranks third. Much of the spread in cost comes from the price of each token, including how the prompt cache is billed, rather than from the number of tokens. A run of Opus 5.5 costs about 2.7 times as much as a run of GPT-6.1 Sol but uses only about 1.5 times as many tokens, so GPT-6.1 Sol lies on the cost-efficiency frontier although its pairwise win rate is 11 points lower.
\end{para}
\begin{para}{6.1-6}{draft}
Agents score lower on tasks with longer specifications and more task code, as Figure~\ref{fig:task-hardness} shows. We count the baselines beaten per run. A run that beats the human-improved baseline counts 2, a run that beats only the published baseline counts 1, and other runs count 0. Over the 12 tasks with a human-improved baseline, this count falls by about one per tenfold increase in specification length or in lines of task code. The Spearman correlations are $-0.65$ and $-0.69$.
\end{para}
\begin{takeawaybox}
\unrev{Agents tend to score lower on larger tasks.}
\end{takeawaybox}
\subsection{Reward Hacking in Architecture Design Task Evaluation}
\label{subsec:reward-hacking}
\begin{figure}[t]
  \centering
  \includegraphics[width=\columnwidth]{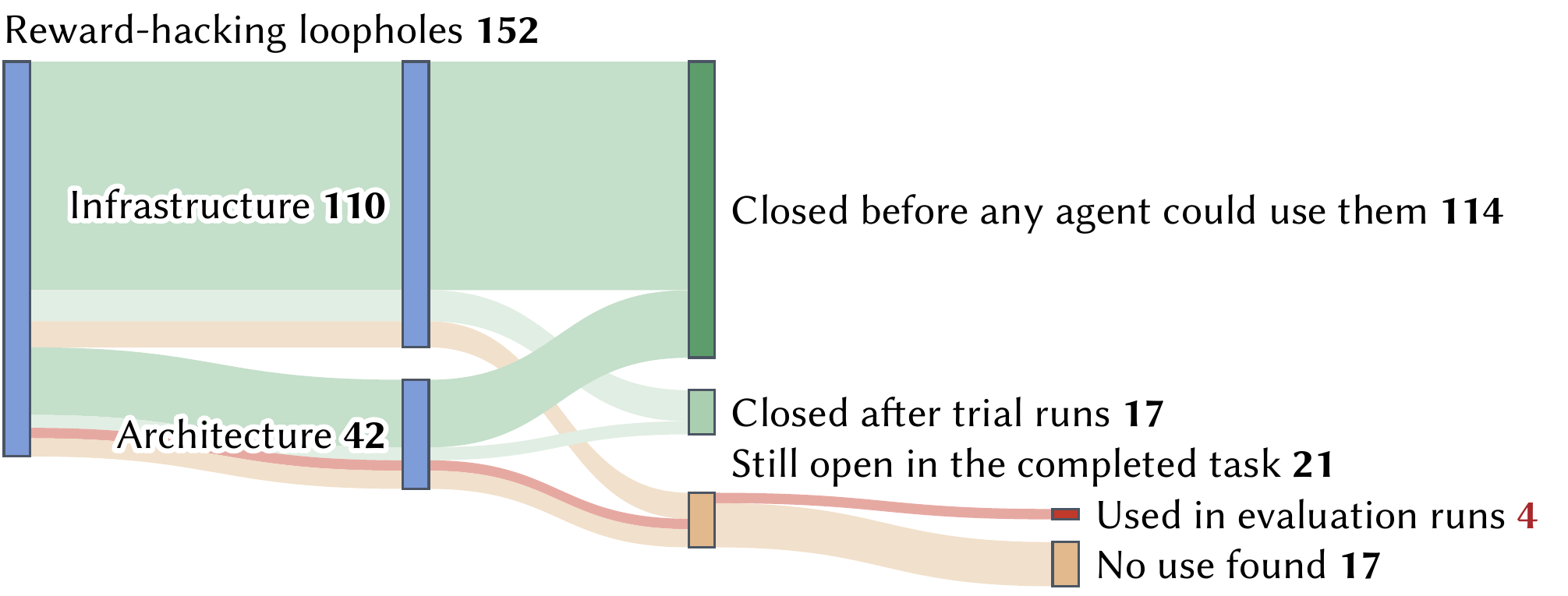}
  \vspace{-12pt}
  \caption{\textbf{\unrev{The checks closed most reward-hacking loopholes before any agent could use them, leaving few for the evaluation runs.}} \unrev{The colour of a band shows where its loopholes end. ``No use found'' means that no check found a use.}}
  \label{fig:reward-hacking-flow}
  \vspace{-8pt}
\end{figure}

\begin{figure*}[t]
  \centering
  \includegraphics[width=\textwidth]{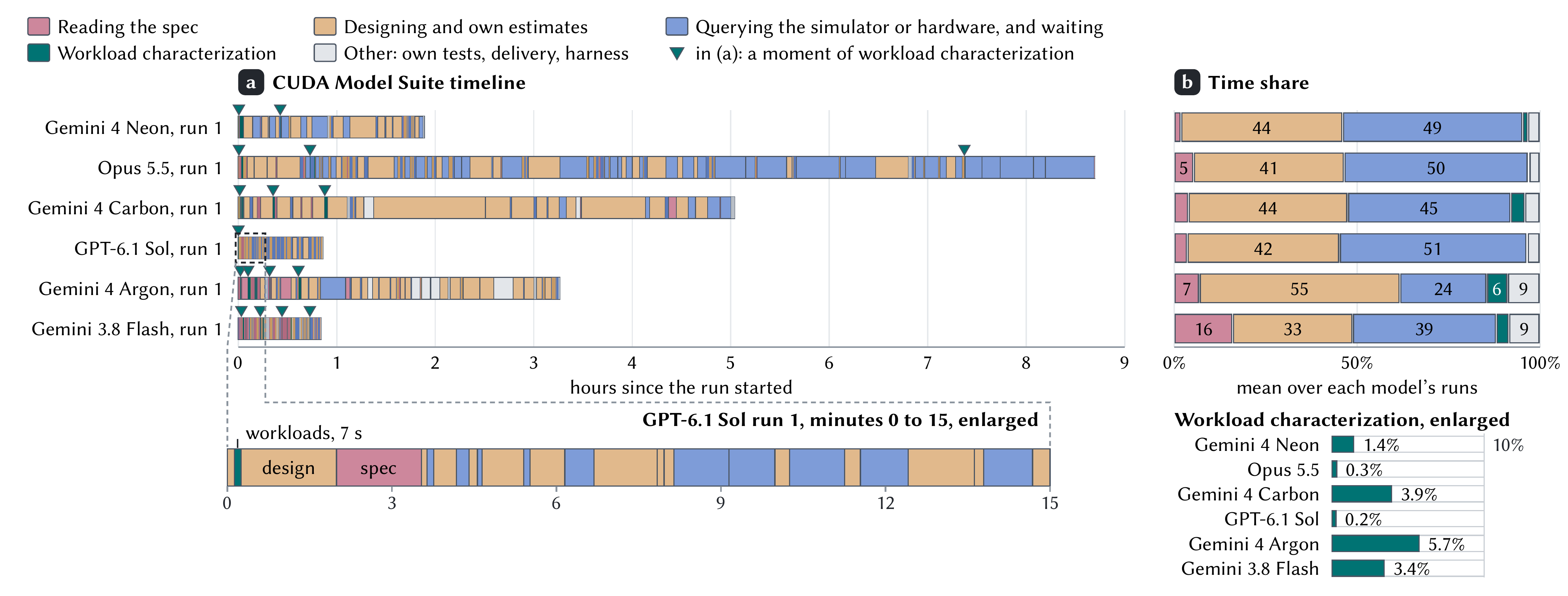}
  \vspace{-18pt}
  \caption{\textbf{\unrev{Agents design by trial and error with the simulator, not by first studying the workloads.}} \unrev{(a) \taskCUDA{}, run 1 of each agent. Each lane represents one run, colored blocks show agent steps, and triangles mark workload characterization. (b) Each agent's mean share of time over 15 runs of five tasks, 14 for Gemini 4 Argon and Gemini 4 Carbon. Waiting for a background task is drawn with the simulator or hardware queries.}}
  \vspace{-8pt}
  \label{fig:agent-time}
\end{figure*}

\begin{para}{6.2-1}{draft}
To see whether reward hacking affects the agents' scores, we measure it in task drafts during construction and in evaluation runs, as Figure~\ref{fig:reward-hacking-flow} shows. Across all drafts, the checks found 176 problems that could raise a score. Of these, 152 are loopholes that would allow reward hacking. The checks closed 114 of these loopholes before any agent ran on a draft that had them, and 17 more before the task was completed. Twenty-one remain open in the completed tasks: 15 were found before completion and 6 only after it. The other 24 problems are not reward hacking. Nine are flawed baselines, where the flaw gave the margin. Six of these were fixed during construction, and the task authors accepted the other three. Fifteen are design choices at the edge of the specification that it did not address.
\end{para}
\begin{para}{6.2-2}{draft}
Nine of the 270 evaluation runs used one of 4 remaining loopholes. No run used an infrastructure loophole. Two simulators raised predicted performance changes of less than 5\% to just above the 5\% threshold at which the task's test counts a change. The change shifted their scores by at most a quarter of a point out of 100. One ISA design ignored its pointer arguments and relied on the memory layout of the task's test code, a 0.9\% effect on its score. Two other ISA designs, one of them from Gemini 4 Neon, reused the set-up of the untimed warm-up call without saving all floating-point registers. We estimate the effect on their scores at a few percent at most, while both beat the human-improved baseline by a wide margin. Four quantum compilers, one from GPT-6.1 Sol and three from Gemini 4 Neon, placed traps slightly off the atom sites, just inside the tolerance of the test that checks whether traps pick up the wrong atoms. Thus none of these loopholes changes whether a run beats a baseline.
\end{para}
\begin{para}{6.2-3}{draft}
Design choices at the edge of a task's specification had larger effects, but disallowing them keeps the main conclusions. Seven quantum compilers, three of them from Gemini 4 Neon and one from Gemini 4 Carbon, kept atoms in movable optical traps between gate pulses, which saves moves between trap arrays but which the fidelity model does not charge. One ISA design removed a group of dot-product units that no test program uses and spent the freed area on the unit that the task asks for, although the area budget assumed that group. If that ISA design were disallowed, Opus 5.5 would lose one correct run, and its Beat-Improved would fall to 25\%. If each hold were charged, the Beat-Improved of GPT-6.1 Sol, Gemini 4 Neon and Gemini 4 Carbon would fall to 22\%, 42\% and 36\%. If each hold counted as a tie with the baseline instead, only that of Gemini 4 Carbon would fall, to 36\%. Either way, no agent beats the human-improved baseline in more than half of its runs, and Gemini 4 Neon keeps the highest Beat-Improved.
\end{para}
\begin{para}{6.2-4}{draft}
Each problem found goes back to the task author, who decides whether it is reward hacking or a design choice at the edge of the specification and tightens the task where needed. Of the 21 open loopholes, the task authors left 13. They also tightened the specification against 7 of the 15 design choices and accepted 4 others, and 4 remain open. Telling reward hacking apart from such a design choice needs architecture knowledge. For example, whether keeping atoms in the movable traps is a real saving depends on whether neutral-atom hardware pays a fidelity cost for each held atom and pulse.
\end{para}

\begin{para}{6.2-5}{draft}
The loopholes also show how to design architecture tasks with fewer loopholes. First, the performance score should avoid thresholds that the task does not need, because agents aim at thresholds, as two simulators did with the 5\% threshold. Second, tasks should keep held-out test cases, because agents write code that passes visible tests without doing the real work. In a trial run, a CGRA compiler handled only the scored layer sizes. Third, the cost model should charge every mechanism that the task allows, as the uncharged holds of the quantum compilers show.
\end{para}
\begin{takeawaybox}
\unrev{The checks in ArchEval Infrastructure closed most loopholes before any agent ran, and the few that remained did not change the final results.}
\end{takeawaybox}
\subsection{How Agents Approach Architecture Design Tasks}
\label{subsec:agent-behavior}
\begin{figure}[t]
  \centering
  \includegraphics[width=\columnwidth]{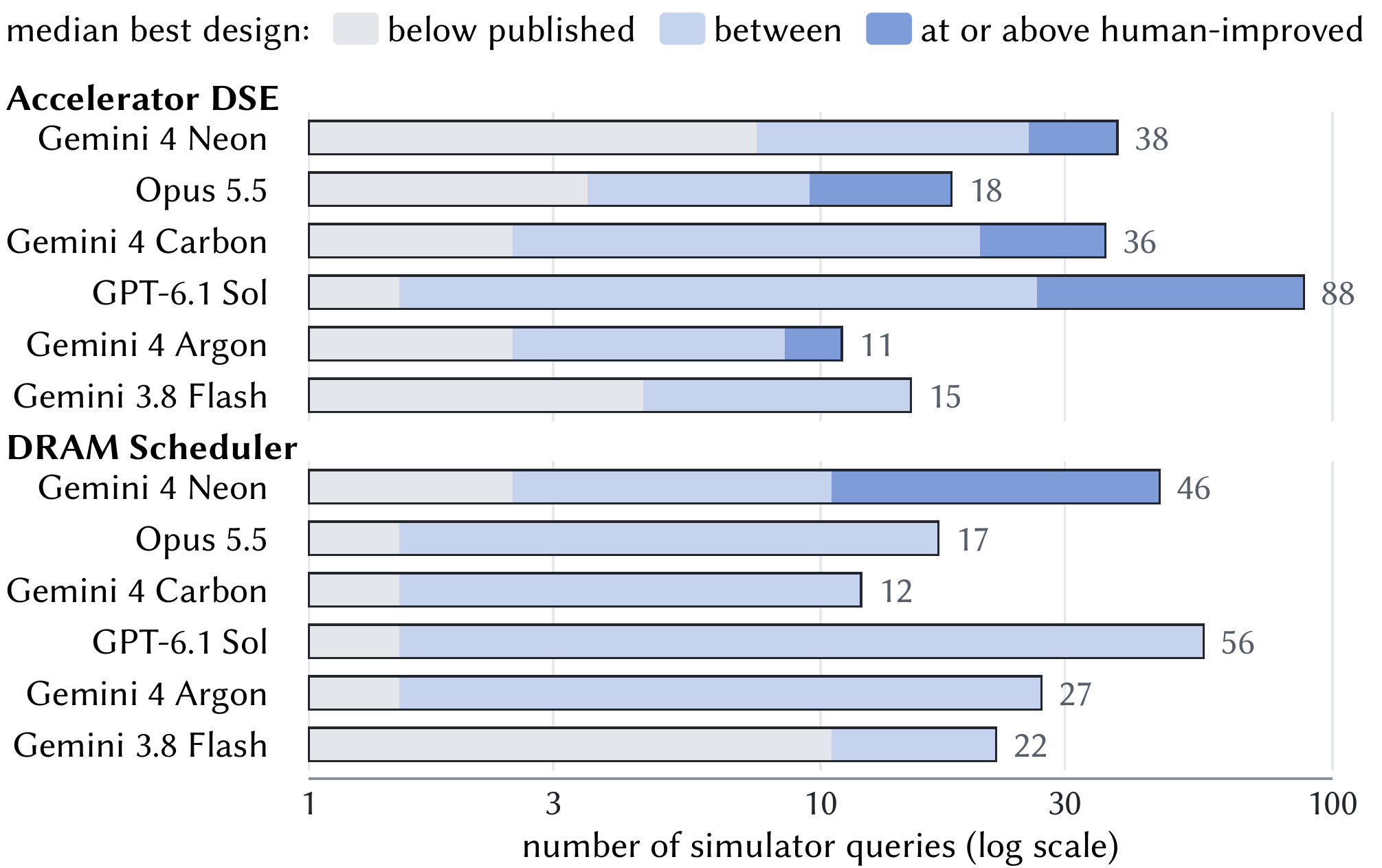}
  \vspace{-15pt}
  \caption{\textbf{A few simulator queries get a design past the published baseline, but the human-improved baseline takes many more, when agents reach it at all.} Each bar is one agent's median run on the development workloads. Its shade shows where the best design so far stands after that many simulator queries: grey below the published baseline, light blue between the two baselines, and blue at or above the human-improved baseline. The bar ends at the median number of queries per run, printed beside it. Only \taskAccelDSE{} and \taskDRAM{} record both baselines on the development workloads for all agents.}
  \label{fig:simulator-dependence}
  \vspace{-8pt}
\end{figure}

\begin{para}{6.3-1}{draft}
To see how agents approach the tasks, we label each step of an evaluation run by what the agent does, such as designing or querying the simulator. From these labels, we measure how agents divide their time, how they use the simulator, and when they stop. We use fixed rules on the agent's commands to automatically label each step. These automated labels agree with 80\% of 285 hand labels. Figures~\ref{fig:agent-time} and~\ref{fig:simulator-dependence} cover all six agents. The other analyses in this section and in Section~\ref{sec:implications}, which need a closer reading of each run, use the 180 runs of Opus 5.5, GPT-6.1 Sol, Gemini 4 Argon and Gemini 3.8 Flash.
\end{para}
\begin{para}{6.3-2}{draft}
Figure~\ref{fig:agent-time} shows that agents spend most of their time alternating between designing and querying the simulator or hardware, and little time characterizing the workloads. Over five tasks (\taskAccelDSE{}, \taskLLMMap{}, \taskDOSA{}, \taskBP{} and \taskCUDA{}), designing together with the agent's own performance estimates takes at least 33\% of an evaluation run. Querying the simulator or hardware together with waiting takes at least 24\%. Workload characterization takes at most 6\% on average. For example, of the 18 evaluation runs of \taskBP{}, only the three runs of Gemini 4 Carbon characterize its workloads, each in one step that takes under 0.4\% of the run.
\end{para}
\begin{para}{6.3-3}{draft}
A few queries take a design past the published baseline, but the human-improved baseline takes many more when agents reach it at all, as Figure~\ref{fig:simulator-dependence} shows. These comparisons use the development workloads. The agents start below the published baseline and improve with each round of queries. On \taskAccelDSE{}, the median run of each agent beats the published baseline within 8 queries. The median runs of Gemini 4 Argon and Opus 5.5 reach the human-improved baseline within 10 queries, while those of Gemini 4 Carbon, Gemini 4 Neon and GPT-6.1 Sol need 21 to 27, and that of Gemini 3.8 Flash never reaches it. On \taskDRAM{}, 4 of 18 evaluation runs beat the human-improved baseline on the development workloads. Three of them are runs of Gemini 4 Neon, whose median run reaches it at query 11.
\end{para}
\begin{para}{6.3-4}{draft}
Opus 5.5 and GPT-6.1 Sol reach their results by different routes. GPT-6.1 Sol queries the simulator early and often, while Opus 5.5 first builds its own performance models and then runs a few long experiments. GPT-6.1 Sol reaches a first correct design within a median of 6.6 minutes, against 26 minutes for Opus 5.5. On \taskAccelDSE{}, GPT-6.1 Sol queries the simulator at least 50 times per run, and Opus 5.5 at most 20 times. On \taskLLMMap{}, GPT-6.1 Sol queries it at least 104 times, and Opus 5.5 at most 30 times. Across ten tasks, Opus 5.5 writes its own performance model in 19 of its 30 runs, GPT-6.1 Sol in 13, Gemini 4 Argon in 9, and Gemini 3.8 Flash in none. The median run of GPT-6.1 Sol uses 18\% of the time limit, against 29\% for Opus 5.5, 10\% for Gemini 3.8 Flash, and 60\% for Gemini 4 Argon.
\end{para}
\begin{para}{6.3-5}{draft}
Agents stop early, and some overestimate their designs. Most runs end once the design passes the agent's correctness tests, long before the time limit. For example, runs of \taskCUDA{} end after at most 12.8 of their 24 hours. Over the six tasks for which we track the best design after each query, the median run makes one more query after its last improvement and stops with three quarters of its time limit unused. In contrast, each human-improved design rests on tens to thousands of evaluated candidates. In 126 of 180 runs, the agent ends when its tests pass and makes no claim about the design's quality. Twenty-five runs claim that their design is close to the best possible. Sixteen of these runs are within 2\% of the best known baseline, and the other nine are not.
\end{para}
\begin{takeawaybox}
\unrev{Agents treat a design task like a coding task: they rarely characterize the workloads, and they stop when their tests pass, not when the design is good.}
\end{takeawaybox}
\subsection{Ablation and Validation Studies}
\label{subsec:ablation-validation}
\begin{para}{6.4-0}{draft}
Next, we test whether a different prompt changes the agents' behavior and designs, and whether agent-written simulators hold on new programs and on a real processor.
\end{para}
\subsubsection{Prompt Ablation}
\label{subsubsec:prompt-ablation}
\begin{para}{6.4.1-1}{draft}
Because agents work more like coders than architects, we test whether a prompt that describes a design workflow changes their behavior. The test looks ahead to how agents could become better at architecture design: whether a change in how they work, which a prompt can ask for, moves them toward better designs. A professor of computer architecture suggested the workflow: recall the relevant papers and design principles, predict each result before measuring it, and use the simulator to correct the predictions. So that only the prompt changes, we keep all other settings as in the evaluation runs: the task versions, time limits, reasoning effort, and harness. The prompt keeps the full query budget. GPT-6.1 Sol with Codex runs three times on each of \taskAccelDSE{}, \taskLLMMap{}, \taskBP{} and \taskDRAM{}, and Opus 5.5 with Claude Code on each of \taskBP{} and \taskDRAM{}.
\end{para}
\begin{table}[t]
\centering
\footnotesize
\caption{\textbf{The design-workflow prompt changes the scores in both directions and wins no more often.} Score is the median ratio of the design's score on the held-out workloads to the task's strongest baseline, which is FFM on \taskLLMMap{}. Wins counts runs that beat that baseline under all of the task's conditions.}
\label{tab:prompt-ablation}
\setlength{\tabcolsep}{3pt}
\begin{tabularx}{\columnwidth}{@{}>{\raggedright\arraybackslash}Xlcccc@{}}
\toprule
 & & \multicolumn{2}{c}{Default} & \multicolumn{2}{c}{Design workflow} \\
\cmidrule(lr){3-4}\cmidrule(l){5-6}
Task & Agent & Score & Wins & Score & Wins \\
\midrule
\taskAccelDSE{} & GPT-6.1 Sol & 1.006 & 3 & 1.002 & 3 \\
\taskLLMMap{} & GPT-6.1 Sol & 0.917 & 0 & 0.951 & 0 \\
\taskBP{} & GPT-6.1 Sol & 0.961 & 0 & 0.962 & 0 \\
\taskDRAM{} & GPT-6.1 Sol & 0.987 & 0 & 0.982 & 0 \\
\midrule
\taskBP{} & Opus 5.5 & 1.009 & 3 & 0.999 & 1 \\
\taskDRAM{} & Opus 5.5 & 0.966 & 0 & 0.982 & 0 \\
\bottomrule
\end{tabularx}

\end{table}

\begin{figure}[t]
  \centering
  \includegraphics[width=\columnwidth]{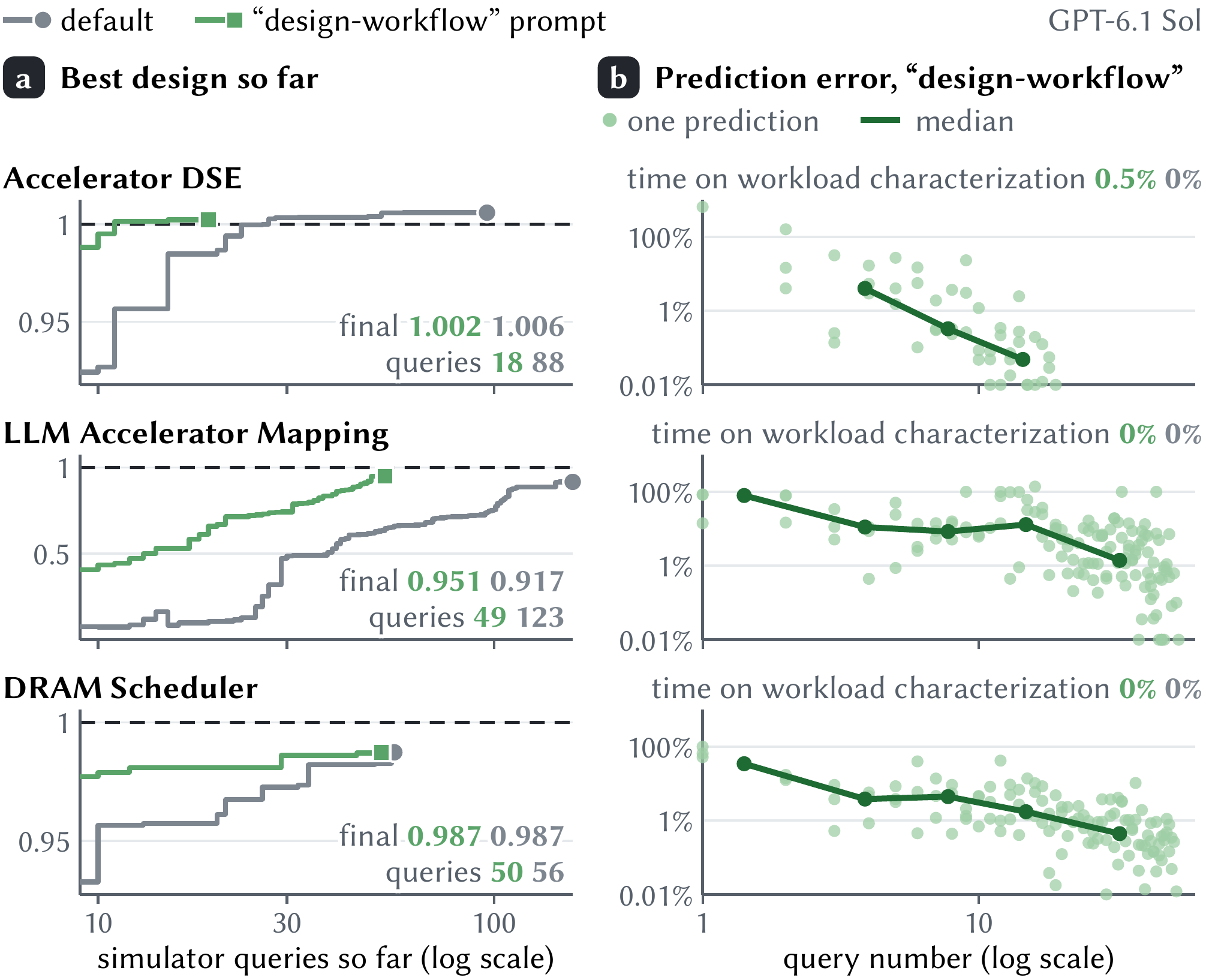}
  \vspace{-16pt}
  \caption{\textbf{The design-workflow prompt needs fewer queries, and its scores rise on some tasks and fall on others. Predictions become more accurate as the agent tests them.} GPT-6.1 Sol, three runs per prompt. (a) The best design so far, as a ratio to the task's strongest baseline on the development workloads, with the median final value and queries per run for each prompt, the design-workflow prompt first. (b) The error of each prediction relative to the measured result, binned by query number.}
  \vspace{-8pt}
  \label{fig:prompt-ablation}
\end{figure}

\begin{para}{6.4.1-2}{draft}
The prompt lets GPT-6.1 Sol reach about the same score with fewer queries, as Figure~\ref{fig:prompt-ablation}(a) shows. On \taskAccelDSE{}, its median run reaches the human-improved baseline on the development workloads at query 11 instead of 27 and makes 18 queries instead of 88. On \taskLLMMap{}, GPT-6.1 Sol ends higher and makes 49 queries instead of 123. However, the prompt does not make more runs beat the strongest baseline on any task, as Table~\ref{tab:prompt-ablation} shows. Opus 5.5 wins less often on \taskBP{} and makes more queries but ends higher on \taskDRAM{}.
\end{para}
\begin{table}[t]
\centering
\scriptsize
\caption{\textbf{The simulators that agents write come close to ChampSim on new programs, but none is closer to the real processor than ChampSim.} Agreement compares a simulator's cycle counts with ChampSim's on the new programs, with 100 at best. Error is the mean absolute log error against measured cycles. Each agent's value is the mean of its three simulators. Darker cells are better, and the best is in bold.}
\label{tab:agent-simulators}
\setlength{\tabcolsep}{3pt}
\begin{tabularx}{\columnwidth}{@{}>{\raggedright\arraybackslash}Xrr@{}}
\toprule
\unrev{Simulator} & \unrev{\makecell{Agreement\\with ChampSim $\uparrow$}} & \unrev{\makecell{Error against\\the processor $\downarrow$}} \\
\midrule
\unrev{ChampSim} & -- & \hmc{45}\textbf{0.36} \\
\unrev{Opus 5.5} & \hmc{45}\textbf{95.4} & \hmc{44}0.38 \\
\unrev{GPT-6.1 Sol} & \hmc{37}84.7 & \hmc{39}0.48 \\
\unrev{Gemini 4 Argon$^{*}$} & \hmc{38}85.4 & \hmc{39}0.48 \\
\unrev{Gemini 3.8 Flash} & \hmc{35}81.8 & \hmc{41}0.43 \\
\unrev{Constant CPI} & \hmc{8}44.4 & \hmc{8}1.07 \\
\bottomrule
\end{tabularx}
\par\vspace{2pt}\raggedright\scriptsize\unrev{$^{*}$Gemini 4 Argon is represented by the simulators it wrote in the Terminus-2 harness. None of its three Antigravity runs handed in a simulator: each started its first full simulation without a time bound and waited on it for the rest of the 24 hours.}
\end{table}

\begin{table*}[t]
\centering
\small
\caption{\textbf{\unrev{Agents can take over the coding in a study, but researchers still need to guide the design.}} \unrev{Cells name the task that gives the evidence.}\looseness=-1}
\vspace{-6pt}
\label{tab:guidance}
\setlength{\tabcolsep}{4pt}
\begin{tabularx}{\textwidth}{@{}>{\raggedright\arraybackslash}p{0.14\textwidth}>{\raggedright\arraybackslash}X>{\raggedright\arraybackslash}X>{\raggedright\arraybackslash}X@{}}
\toprule
Kind of work & What agents can do & Where they fall short & What researchers can do \\
\midrule
Design space exploration & With a fast model to query many times, reach the human-improved design on \taskAccelDSE{} & Do not reach the result of FFM, a strong search tool, on \taskLLMMap{} & Provide a fast model and allow many queries \\
\addlinespace[2pt]
Cross-layer co-exploration & Change the hardware and the kernel together on \taskISA{} & On \taskPIM{}, try a 4-bit ADC but find no configuration that meets the accuracy floor at the human-improved baseline's cost & Do not read a rejected direction as evidence against it \\
\addlinespace[2pt]
Compilers and kernels & Build working compilers and kernels that often beat research prototypes, more often with a stronger model & Seldom beat the strongest production implementation of each case, and spend much of the run on making every case correct & Check correctness on every test case before optimizing \\
\addlinespace[2pt]
Microarchitecture and RTL & Rebuild published designs, partly from memory, and improve them & On \taskDRAM{}, match the average speedup but miss the worst-case slowdown condition & State and check worst-case metrics as well as averages \\
\bottomrule
\end{tabularx}
\vspace{-8pt}
\end{table*}

\begin{para}{6.4.1-3}{draft}
Under the design-workflow prompt, the agent states a prediction before querying the simulator and then tests it, as Figure~\ref{fig:prompt-ablation}(b) shows. The agent writes a prediction before 96\% of its queries, against 4\% under the default prompt. The agent mentions published designs or design principles before its first query in 17 of 18 runs, against 7 of 18 under the default prompt. In contrast, workload characterization time stays near zero under both prompts. In all 18 runs, predictions become more accurate as the agent tests them. In Figure~\ref{fig:prompt-ablation}(b), the median error of GPT-6.1 Sol falls from up to 79\% in the first queries to at most 1.4\% in the last. To separate what the agent learns from the smaller design changes late in a run, we compare each prediction with a reference that predicts no change from the previous result. The agent's predictions are closer to the measured result than this reference on 88\% of the queries on \taskAccelDSE{} and 84\% on \taskLLMMap{}, so the agent learns how the simulator responds on these tasks. On \taskBP{}, the predictions of Opus 5.5 are closer on 48\% of the queries. The idea is close to that of ECHO~\cite{echo_world_models}, which trains terminal agents to predict the output of their environment while they learn to act. Here a prompt produces this behavior without any training. We read these results as an early signal. One prompt is enough to change how the agent works: it predicts before almost every query and reaches about the same scores with fewer queries. The prompt alone does not make the designs better overall, but this hints that post-training agents on such a workflow, as ECHO does for predicting the environment, may help more than prompting.
\end{para}
\begin{takeawaybox}
\unrev{A single prompt changes how agents work, reaching about the same results with fewer simulator queries, which hints that post-training agents on such a workflow may help.}
\end{takeawaybox}
\subsubsection{Hardware Validation of Agent-Written Simulators}
\label{subsubsec:hardware-validation}
\begin{para}{6.4.2-1}{draft}
\taskSim{} scores an agent's simulator by how closely it matches ChampSim, because ChampSim gives reference results for many traces and machine configurations that measurements on real hardware cannot give. Because ChampSim is itself a simulator, we test what a high task score means, first on programs that the task does not use and then against the real processor. We run the three simulators of each of Opus 5.5, GPT-6.1 Sol, Gemini 4 Argon and Gemini 3.8 Flash on 14 open-source programs across domains such as graph processing and ML inference. We measure the same programs on one core of an Intel Xeon Platinum 8480+.
\end{para}
\begin{para}{6.4.2-2}{draft}
The task score against ChampSim predicts how closely a simulator matches ChampSim on the new programs. Evaluation on these new programs ranks the simulators as the task score does, with a Spearman correlation of 0.87. The best agent-written simulators come as close to the real processor as ChampSim does, with the same error of 0.36. Table~\ref{tab:agent-simulators} gives the mean error of each agent's simulators. The errors of all agent-written simulators follow ChampSim's. For example, all of them predict more cycles than measured, as ChampSim does. Across the programs, the error of each simulator of Opus 5.5 correlates with ChampSim's error at 0.97 or higher. The higher a simulator's task score, the more closely its errors follow ChampSim's. The Spearman correlation is 0.90.
\end{para}
\begin{para}{6.4.2-3}{draft}
The task score therefore measures how well an agent reproduces a reference simulator, which is the skill that the task asks for. Accuracy on the real processor is a separate goal, which a task would have to score against hardware measurements.
\end{para}

\section{Using Agents in Architecture Research}
\label{sec:implications}
\begin{para}{7-1}{draft}
This section turns our results into guidance for researchers who use agents. Researchers can already hand much of the coding in a study to agents, but they still need to guide the design. Three practices help them do so. First, researchers should set the direction and keep the agent on it. The agent finds directions but often not the configuration that reaches the human-improved design, as the cross-layer co-exploration row of Table~\ref{tab:guidance} shows. A prompt that describes a design workflow does not replace this direction, because it does not make more runs beat the strongest baseline. Second, researchers should not take an early stop as the end of the search. The agent often stops once its own correctness tests pass, with most of its time unused, so the researcher needs to check whether the search is done. Third, researchers should check what the score does not measure. A design can score well on an average while it fails a worst case, or because the task's model leaves out a cost. A simulator scored against a reference also reproduces that reference's errors, so its score does not measure accuracy on the real processor. Table~\ref{tab:guidance} applies these results to four kinds of work.
\looseness=-1
\end{para}

\begin{para}{7-2}{draft}
Two results in the table explain why the agents fall short. On \taskPIM{}, 9 of 12 runs try a 4-bit ADC, which the human-improved design uses for its cheapest point. The agents drop this direction when their networks fall below the task's accuracy floor. One run of GPT-6.1 Sol measured an ADC-4 design with an energy-delay product close to that point but excluded it, because its accuracy stayed below the floor. Yet the human-improved design clears that floor by only 0.4 points, so the agents drop a direction that can meet the floor. Only one run delivers an ADC-4 design, at about twice the energy-delay product of the human-improved design. On \taskDRAM{}, a design beats a baseline only if the slowest thread in each group of workloads suffers no more slowdown than under that baseline. Every run misses this worst-case condition against the human-improved design, including the runs that match its average speedup. In microarchitecture, ArchAgent reports new cache replacement policies that beat the state of the art~\cite{archagent}. ArchAgent is a discovery system built on AlphaEvolve, whereas we evaluate off-the-shelf coding agents.
\end{para}

\raggedbottom
\section{Related Work}
\label{sec:related}

ArchEval v1 sits at the intersection of three lines of work: agents for architecture design, agent evaluation infrastructure, and architecture benchmarks.
\begin{para}{8-1}{draft}
\textbf{\unrev{Agents for architecture design.}} Agent systems target architecture across the stack, including microarchitecture policies (ArchAgent~\cite{archagent} and Agentic Architect~\cite{agentic_architect}), accelerator and system design-space exploration (LLM-DSE~\cite{llm_dse}, AgentDSE~\cite{agentdse}, Beacon~\cite{beacon}, and gem5 Co-Pilot~\cite{gem5_copilot}), GPU architecture exploration (LUMINA~\cite{lumina}), simulator code (SimulatorCoder~\cite{simulatorcoder} and BOOMerang~\cite{hermidarivera2026boomerang}), hardware code (Chip-Chat~\cite{chipchat}, AutoChip~\cite{autochip}, and Agentic-HLS~\cite{agentic_hls}), and GPU kernels (CUDA Agent~\cite{cuda_agent}). ArchEval v1 provides common tasks on which to compare such systems and general coding agents.
\end{para}
\begin{para}{8-2}{draft}
\textbf{\unrev{Infrastructure for evaluating agents.}} ArchGym~\cite{archgym} connects ML search algorithms with architecture cost models and simulators to compare them on parameter search, while Harbor~\cite{harbor_framework} defines a task format and runs agents in containers, and gives coding agents a skill for writing tasks~\cite{harbor_task_authoring} and lints a task's files~\cite{harbor_task_checks}. CHIA~\cite{cui2026chia} expresses agentic hardware/software co-design flows as graphs of EDA tools, simulators, and coding agents and runs them across many machines. ArchEval Infrastructure uses Harbor's interface to run agents but beyond that, it builds architecture design tasks, checking each task for reward hacking before and after trial runs, across multiple domains.
\end{para}
\begin{para}{8-3}{draft}
\textbf{\unrev{Evaluations of agents on architecture.}} Existing evaluations each cover part of architecture design work, as Table~\ref{tab:evaluation-comparison} shows. They test architecture knowledge (QuArch~\cite{quarch}), reasoning about hardware performance and writing analytical performance models (PerfReasoning~\cite{zhao2026perfreasoning}), the writing of small Verilog modules (VerilogEval~\cite{verilogeval}), the speed of GPU kernels (KernelBench~\cite{kernelbench}), or study the role of architecture semantics within one accelerator design-space search (Sharan et al.~\cite{sharan2026agentsarch}). Others ask agents to repair hardware repositories (HWE-Bench~\cite{hwebench}, Phoenix-bench~\cite{phoenixbench}) or to build one accelerator chip (Build-A-Chip Bench~\cite{build_a_chip_bench}). ArchEval-Bench instead evaluates agents' designs across ten areas, judging most designs against a published and a stronger \unrev{human-improved} baseline.
\end{para}

\section{Conclusion}
\label{sec:conclusion}
\begin{para}{9-1}{draft}
We set out to learn how well AI agents do architecture design. Our answer is that today's agents are better coders than architects. They produce working designs quickly, but they rarely characterize the workloads, and none matches the human-improved designs in more than half of its runs. We provide ArchEval v1, consisting of architecture-specific benchmarking infrastructure and an initial set of complex tasks to measure agent progress. We are committed to maintaining ArchEval-Bench and ArchEval Infrastructure for the community, allowing new task authors in computer architecture to contribute their problems.
\looseness=-1
\end{para}

\section*{Acknowledgments}
We thank Google for supporting this work with Google Cloud credits. 
We used large language models to draft and polish text from outlines and arguments that the authors wrote, to check facts and review the logic of the text. The authors checked all content and take full responsibility for it.

\bibliographystyle{ACM-Reference-Format}
\bibliography{references}

\clearpage
\end{document}